\documentclass[review,3p,sort,compress]{elsarticle}
\usepackage{graphicx}
\DeclareUnicodeCharacter{2009}{\thinspace}
\usepackage{dcolumn} 
\usepackage[export]{adjustbox}
\usepackage[colorlinks]{hyperref}
\usepackage{amsmath}
\usepackage{amstext}
\usepackage{amssymb}
\usepackage{latexsym}
\usepackage{dsfont}
\usepackage{textcomp}
\usepackage{ulem}
\usepackage{siunitx}
\usepackage[capitalise]{cleveref}
\usepackage{multirow}
\usepackage{color}
\usepackage{epstopdf}
\usepackage{caption, subcaption}
\usepackage{bm}
\usepackage{soul,color}
\soulregister\cite7
\usepackage{hyperref}
\usepackage[english]{babel}
\usepackage{lipsum}
\usepackage{resizegather}
\usepackage{graphicx}
\usepackage{dcolumn}
\usepackage{bm}
\usepackage{mathtools,upgreek}
\usepackage{tabularx,ragged2e,booktabs,caption}
\usepackage{bigdelim,bigstrut}
\usepackage{xcolor}
\usepackage{enumitem}
\usepackage{mathtools}
\usepackage{array}
\usepackage{natbib}

\graphicspath{{figures/}}

\DeclarePairedDelimiterX{\infdivx}[2]{[}{]}{#1\;\delimsize\|\;#2}

\newcommand{\etal}{\textit{et~al}.}

\renewcommand{\vec}[1]{\bm{\mathrm{#1}}}

\newcolumntype{C}[1]{>{\centering\arraybackslash}m{#1}}

\hypersetup{
	colorlinks=true,
	linkcolor=blue,
	filecolor=blue,      
	urlcolor=blue,
}

\let\oldincludegraphics\includegraphics
\renewcommand{\includegraphics}[2][]{%
  \oldincludegraphics[scale=0.8, #1]{#2}%
}

\begin{document}

\begin{frontmatter}


\title{Compact Mechanical Localization and Transferrable Motif Extraction in Quasicrystalline Lattices}




\author[UML]{Weidi Wang}
\author[UML]{Alireza V. Amirkhizi\corref{cor1}}
\ead{alireza_amirkhizi@uml.edu}

\cortext[cor1]{Corresponding author}

\address[UML]{Department of Mechanical and Industrial Engineering,
University of Massachusetts Lowell, Lowell, MA, USA}


\date{\today}

\begin{abstract}

This work investigates the eigenspectra and vibrational localization of two quasicrystalline mechanical lattices, constructed with Penrose and Einstein Hat patterns. Compactly localized modes are observed and analyzed, particularly in the Hat lattice. Such compact localized states exhibit confined motion within spatially recurring motifs. We show that such behaviors arise from both the motif internal dynamic equilibrium and destructive interference at the motif-boundary interface, suppressing the mechanical coupling to the surrounding network. A motif-extraction approach is developed to identify the localizing motifs and determine their independent contributions to the global modal spectrum.
The motif extraction leads to a transferrable collection of such microstructures that can produce localization in arbitrary host structures. Leveraging the connection between recurring local geometry to degenerate eigenmodes in each extracted motif, a predictive computational approach is presented. By identifying mechanically equivalent motif occurrences, eigenmode information can be estimated for unseen networks including localized frequencies, spatial distributions, and multiplicities, without repeated full-scale eigenvalue computation. Using the extracted motif collection, an inverse design approach is also proposed by transferring motifs into different host domains, enabling direct prescription of singular or degenerate eigenmodes with desired localization frequency and location.  
The motif-transfer approach offers a flexible design route to mechanical metamaterials and phononic structures for targeted motion confinement, desirable for applications in sensing, waveguide, and energy harvesting.

\end{abstract}


\end{frontmatter}




\section{Introduction}

Quasicrystalline (QC) \cite{shechtman_metallic_1984} systems are highly ordered but quasiperiodic structures, combining characteristics of both crystalline and amorphous media.
Their geometry and physics have been studied heavily across different disciplines including quantum physics \cite{kohmoto_electronic_1986,chen_decoding_2023,kraus_topological_2012, uri_superconductivity_2023}, electromagnetics \cite{ma_multicomponent_2022,ma_quasiperiodic_2022}, and optics \cite{lin_light_2018, li_transmission_2023}. Exciting opportunities have been introduced such as broadband absorption \cite{ma_multicomponent_2022}, superconductivity \cite{sandberg_josephson_2024,uri_superconductivity_2023}, and compact localization \cite{kohmoto_electronic_1986,chen_decoding_2023}. Among these intriguing features offered by QC systems, localization has attracted attention across various fields, alongside mathematical studies of their spectral properties \cite{kohmoto_electronic_1986,lin_light_2018,pal_topological_2019,damanik_discontinuities_2022}. It leverages the aperiodic order to spatially confine energy transport without requiring random disorder. Notably, localization can also be achieved in periodic systems via resonance hybridization, giving rise to frequency-selective energy confinement \cite{beardo_resonant_2024}.
However, the implications of the aperiodic QC order in mechanical wave propagation and vibrational behavior are less studied. To this end, lattice materials and mechanical metamaterials (MMs), i.e. media with highly architectured microstructure, offer a promising realizable physical platform for examining and translating these theoretical insights into controllable mechanical properties. 
Motivated by the localization potential in QC systems, this paper aims to investigate localized elastic modes in Penrose and Einstein Hat-based beam networks, focusing on the relationship between local structural motifs, spatial confinement, and spectral degeneracy.

In mechanics and acoustics context, existing architected systems designed for controlling wave and vibration behaviors heavily rely on cellular architected materials such as phononic crystals (PCs) \cite{NematNasser2015,Allam2020} and metamaterials (MMs) \cite{Hussein2014,morris_expanding_2022,wang_generative_2024,HeidariShirazi2026,Pereira2026}. These designs often employ periodic inclusions of microstructures to engineer interaction with stress waves. 
The periodic cellular design philosophy is widely adopted due to simple design generation, predictable spatial patterns for homogenization, and convenient simulation of a finite unit cell with Bloch periodic boundary conditions \cite{wang_reduced_2023}.
At the opposite extreme, fully random/disordered MMs can produce rich material properties \cite{liu2025disordered} but are intrinsically difficult to repeat and predict.
The mathematically deterministic patterns of QCs provide a regularized design approach for creating non-periodic structures that exhibit apparent cellular disorder and can provide additional functionalities unseen in periodic systems.

Extensive work has been performed for elastic wave and vibration of 1D Fibonacci \cite{del_toro_dynamic_2024} and 2D Penrose type systems and their variants \cite{Glacet2019}. In 1D Fibonacci systems, quasiperiodic modulation of material properties lead to localized states and topological edge states \cite{silva_phononic_2019,pal_topological_2019}. With enforced reflection symmetry, 1D Fibonacci systems can lead to edge-localization-induced waveguide \cite{davies_symmetry-induced_2022} with enhanced robustness over periodic systems. 
The self-similarity induced spectral gaps found in Fibonacci tilings can further be used to generate super band gaps \cite{davies_super_2024}. Such unique spectral and localization behaviors therefore enabled expanded design opportunities with gradation \cite{davies_graded_2023}.
For Penrose-type elastic metamaterials, Beli \etal\cite{beli_wave_2022,beli_mechanics_2021} reported highly directional wave propagation and revealed
high-order wave features of QC plates with rotational symmetries.
Building upon their prior work, Beli \etal \cite{beli_interface_2025} further investigated the interface states induced by broken inversion symmetries in 2D Penrose lattices and experimentally demonstrated application in topological waveguides that do not require time-reversal symmetry breaking. With the advancement in mathematical discovery of QCs, a more recent QC pattern, Einstein Hat \cite{Smith2024} and its variants \cite{Smith2024chiral}, have started to attract interest in mechanics and material engineering community. Elastic properties such as isotropy and near-zero Poisson's ratio \cite{clarke_isotropic_2023, moat_class_2024,rieger_macroscopic_2024} have been demonstrated in Hat lattices. However, the dynamic response of Hat systems has not been reported in literature. 

Having studied the current and expanding literature on the dynamic properties of QC lattices, a knowledge gap can be identified in bridging the aperiodic yet recurrent geometry of mechanical QC systems to their localization behaviors. The present work numerically investigates the 2D Penrose and Hat lattices using beam networks with focus on their spectral behavior and compact localized state (CLS), connecting local geometry and mechanical coupling to the spatial and spectral organization of the modes. Compactly localized vibrational modes are demonstrated in both lattices, from which recurrent spatial clusters (referred to as motifs) are identified. 
While various spatially repeating local patterns can be found in QC architectures, the deterministic and quasi-periodic tiling rules make such repetition aperiodic, enforcing diverse local configurations in an ordered manner. The varied local connectivity and geometric arrangements therefore can host a broader set of candidate resonant motifs which are less seen in periodic or random media.
We relate the spatial occurrence of motifs with the global degeneracy of QC samples, and show that the motif motion dominates the modal response with near-zero energy leakage to the environment. 
The hat lattice exhibits more spatially confined localization than Penrose, and possesses multiple spectral degeneracies related to its dense motif distribution. To the best of the authors’ knowledge, this work provides the first systematic investigation of localized elastic vibrations and their associated structural motifs in Hat-based elastic networks.

The mechanical conditions giving rise to compact local confinement are elucidated, including both the motif internal equilibrium and interface cancellation, which together guarantee the preservation of localization regardless of external connectivity as well as retained localization frequency. For motif-rich quasicrystalline networks, these conditions offer two opportunities. First, recurring mechanically equivalent motifs enable efficient spectral and modal prediction. Due to the lack of periodicity, predicting dynamic responses of QC systems can be challenging as every new sample selection requires additional computation. To this end, the proposed motif-based computational approach leverages the recurrent motifs and their generation of CLS, directly predicting the localization frequency, location, and multiplicity. Second, due to the motif-boundary cancellation at their CLS frequencies, the localized motion is fully decoupled from the environment. We show that the localizable motifs can be transferred into new architectures to create targeted localization response and degeneracy. Such a motif-transfer design approach offers a new versatile route for inverse generation of diverse functional microstructures for tailored wave and vibration control applications such as sensing, energy harvesting, and waveguiding. By placing the transferrable motifs into periodic cells, supercells, or aperiodic networks, we show that desirable dynamic properties can be directly prescribed, such as Bloch flat bands \cite{karki_non-singular_2023,samak_direct_2024} and energy-confinement patterns \cite{riva_creating_2025,riva_enhanced_2025}, which would otherwise require parameter optimization \cite{karki_non-singular_2023}, defect-specific tuning \cite{li_tunable_2027}, or topological band engineering \cite{maddi_acoustic_2026,pal_topological_2019,rosa_exploring_2021}. 

This paper is organized as follows. The QC problem setup and spectral analysis are first presented in \cref{sec:spectral} with demonstration of localized modes. Then we analyze the conditions for generating compact localized states (CLSs), and present a motif extraction approach in \cref{sec:local}. The extracted CLS-generating motifs further utilized for predicting spectral and modal behaviors of new QC samples in \cref{sec:predict}. Lastly, two example applications are presented in \cref{sec:transfer}, where the transferrable motifs are employed to create prescribed Bloch flat band and confined localization pattern.














\section{Spectral analysis}\label{sec:spectral}
\begin{figure}[htbp]
    \centering

    \begin{subfigure}[t]{0.49\linewidth}
        \centering
        \includegraphics[width=0.8\linewidth]{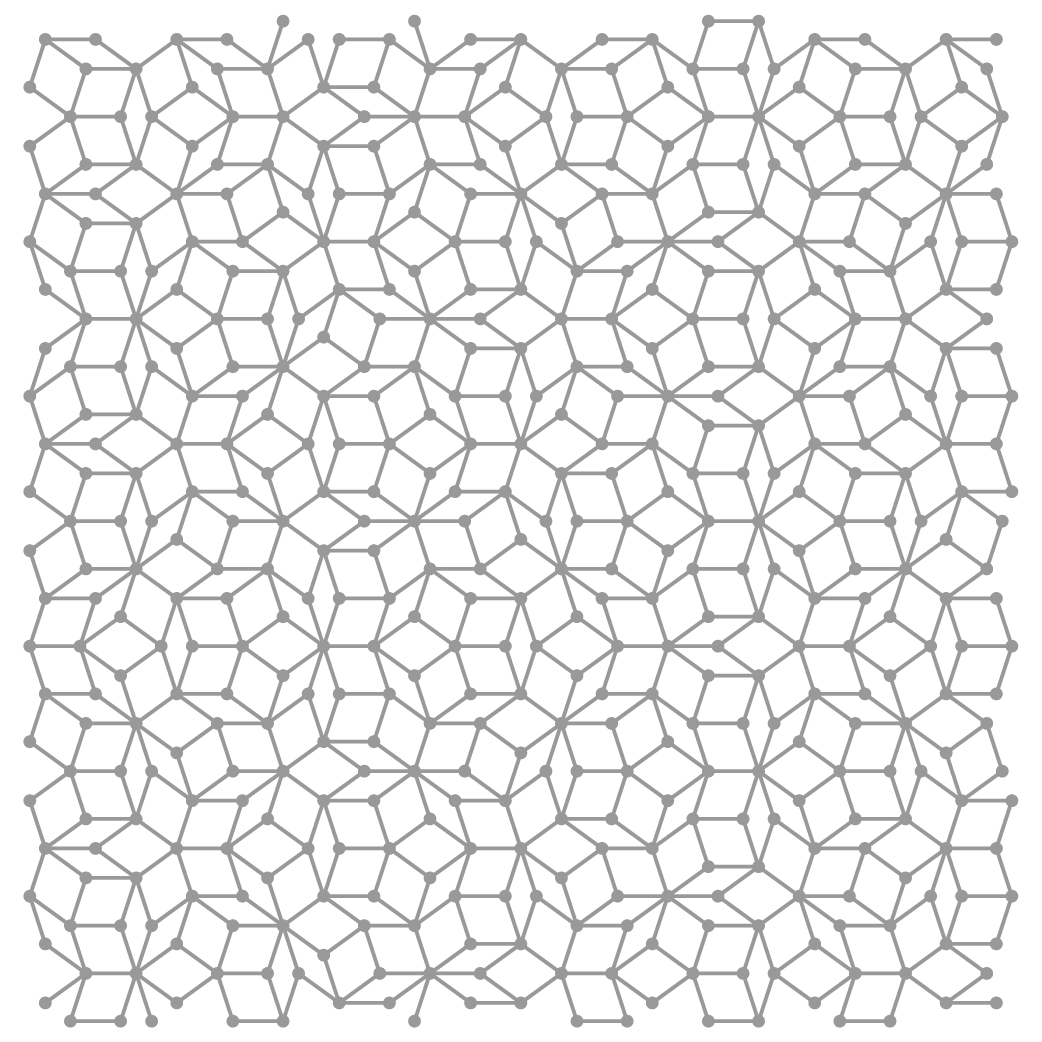}
        \caption{Penrose lattice}
        \label{fig:penrose_geometry}
    \end{subfigure}
    \hfill
    \begin{subfigure}[t]{0.49\linewidth}
        \centering
        \includegraphics[width=0.8\linewidth]{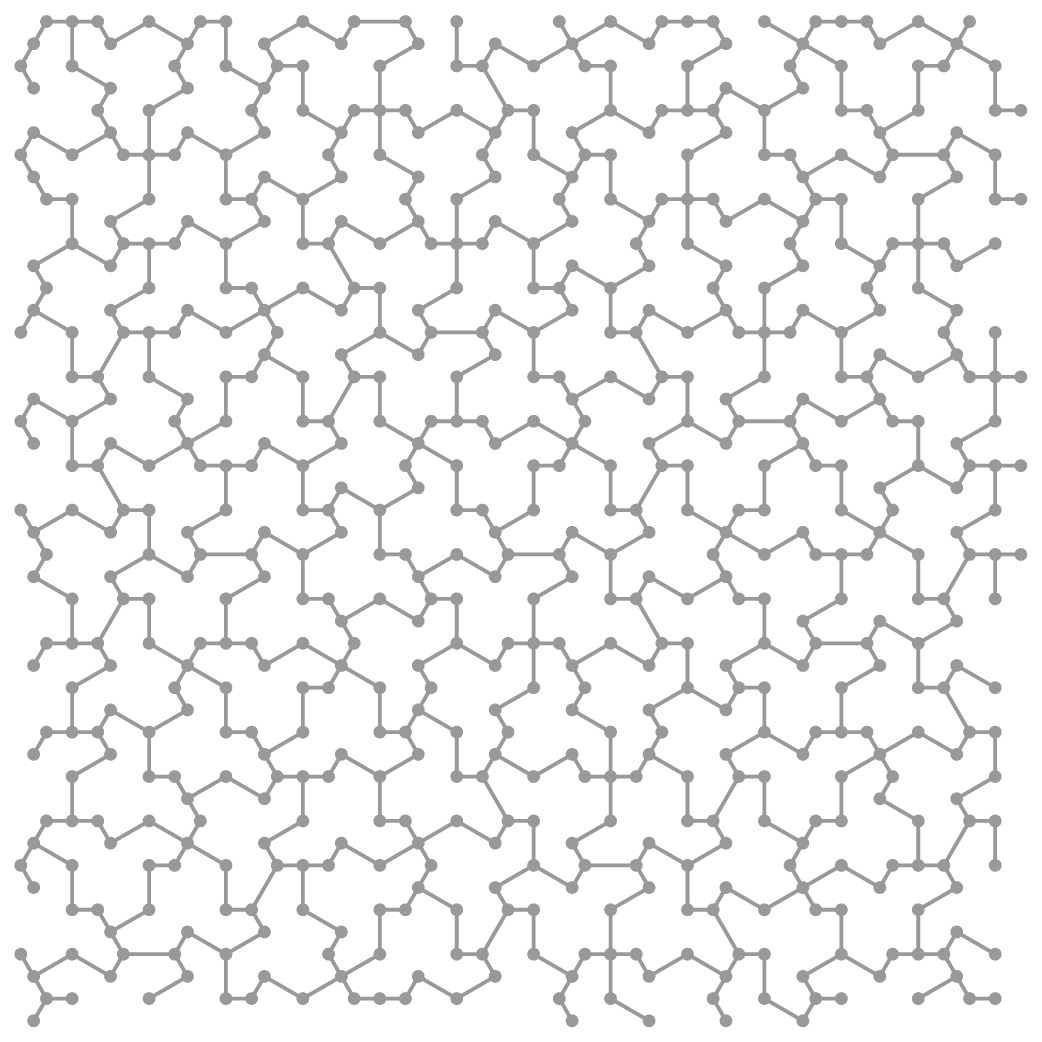}
        \caption{Hat lattice}
        \label{fig:hat_geometry}
    \end{subfigure}

    \caption{Geometries of the studied Penrose and Hat lattices. Both geometries are cropped into a square domain with side length~$a=20$ m, and the longest edge in each lattice is controlled to be 1 m. Note that scaling down the length dimension will scale up the frequency to the same factor (e.g. if the lattices are printed with edge length of 1 mm, the frequency units in all calculation will be simply kHz).}
    \label{fig:lattice_geometries}
\end{figure}

A typical modeling step for architectured materials is the eigenfrequency analysis, which reveals both the natural frequencies and the vibrational mode shapes. For systems designed for dynamic applications, the behaviors of mode shapes are of particular interest as they constitute the basis vectors that describe the dynamic behaviors. For periodic cellular structures such as metamaterials and phononic crystals, the imposed Bloch boundary condition reduce the studied domain to only one repeating unit cell and produce a Bloch band structure which encodes wave speeds, directionality, and band gap information. Due to the absence of Bloch periodicity, the intrinsic dynamic properties of quasicrystalline architectures cannot be characterized through conventional Bloch analysis of a single repeating unit cell. We therefore investigate these properties using free vibration analysis for finite sized domains of representative quasicrystalline lattices, see \cref{fig:lattice_geometries} for the geometric layout of the studied Penrose and Hat lattices. The Hat geometry is generated through the rules established in \cite{Smith2024}.


The lattices are modeled as beam networks with standard Timoshenko beam elements connecting neighbor nodes. Each beam has a rectangular cross section with width
$b=0.1\,\mathrm{m}$ and thickness $h=0.05\,\mathrm{m}$. The beam lengths for Einstein Hat are set so that the longest edge of a Hat unit cell is 1 m. For the Penrose, each edge length is also 1 m. The lattice networks are generated by selecting an~$a$ by $a$ sized nominal window from their underlying geometry.
To avoid creating short beam elements at the boundary, only complete beams within the prescribed window are retained, and the original nodal positions and beam lengths are preserved. 
The assigned linear elastic material properties are Young's modulus
$E=3~\mathrm{GPa}$, Poisson's ratio $\nu=0.3$, and mass density
$\rho=1000\,\mathrm{kg}\,\mathrm{m}^{-3}$,
representative of rigid polymers such as polystyrene or PMMA.
A diagonal lumped mass matrix is constructed from the beam
geometry. For a beam $e$ of length $L_e$, its mass is
$m_e = \rho b h L_e$.
Half of this mass is assigned to each endpoint. Each beam
also contributes an adopted lumped rotational inertia
$m_eL_e^2/24$ to each endpoint. Summing over the set
$\mathcal{E}_i$ of beams incident on node $i$ gives
$
    m_i = \frac{1}{2}\sum_{e\in\mathcal{E}_i} m_e,
 $ and $
    J_i = \frac{1}{24}\sum_{e\in\mathcal{E}_i} m_eL_e^2
$ for nodal inertial quantities.
For the nodal degrees of freedom
$(u_{x,i},u_{y,i},\theta_i)$, the corresponding mass block is
$ \operatorname{diag}(m_i,m_i,J_i)$.
Each beam element is described by  a \(6\times6\) Timoshenko stiffness matrix that maps nodal degrees of freedoms (DOFs) to nodal reaction loads. The element stiffness matrix can be found in \cite{amirkhizi_reduced_2018}. The beam-based stiffness formulation has been widely adopted in metamaterials and QC lattice materials \cite{amirkhizi_reduced_2018,Glacet2019} as it capture all elementary motion including axial extension, bending, rotation, and shear motion. Fine-tuning the beam stiffness parameters further allows accurate reduced-order modeling \cite{wang_reduced_2023} of wave dynamics in continuum systems.
The global stiffness matrix $\vec{K}$ is assembled by adding the coordinated-transformed element local stiffness matrices at the corresponding nodal DOFs. The global mass matrix~$\vec{M}$ is a diagonal matrix whose diagonal entries list the translational mass and rotational inertia of each node, with consistent indexing with the DOFs used in~$\vec{K}$. After assembling the system matrices, the vibration modes are obtained from the standard eigenvalue formulation: 
\begin{equation} \mathbf K\boldsymbol{\psi}-\omega^2\mathbf M\boldsymbol{\psi}=\vec{0},\label{eq:eigen}\end{equation}
where~$\omega=2\pi f$ is the angular frequency and~$\vec{\psi}$ is the eigenvector representing a mode shape. Such a free vibration eigen-analysis provides useful spectral and modal information and is a standard analysis step for vibrational/dynamic systems.

Although the length unit of meters is used for numerical illustration throughout this work, the linear elastic results apply to geometrically similar structures at other scales, if the element stiffness and mass matrices are constructed the same way. Uniformly scaling all geometric dimensions by a factor $s$ (while retaining the same material properties and corresponding boundary conditions) will preserve the dimensionless mode shapes and rescales the eigen frequencies by $f'=f/s$.

\subsection{Density of states}

\begin{figure}[htbp]
    \centering
    \begin{subfigure}[t]{0.48\linewidth}
        \centering
        \includegraphics[width=\linewidth]{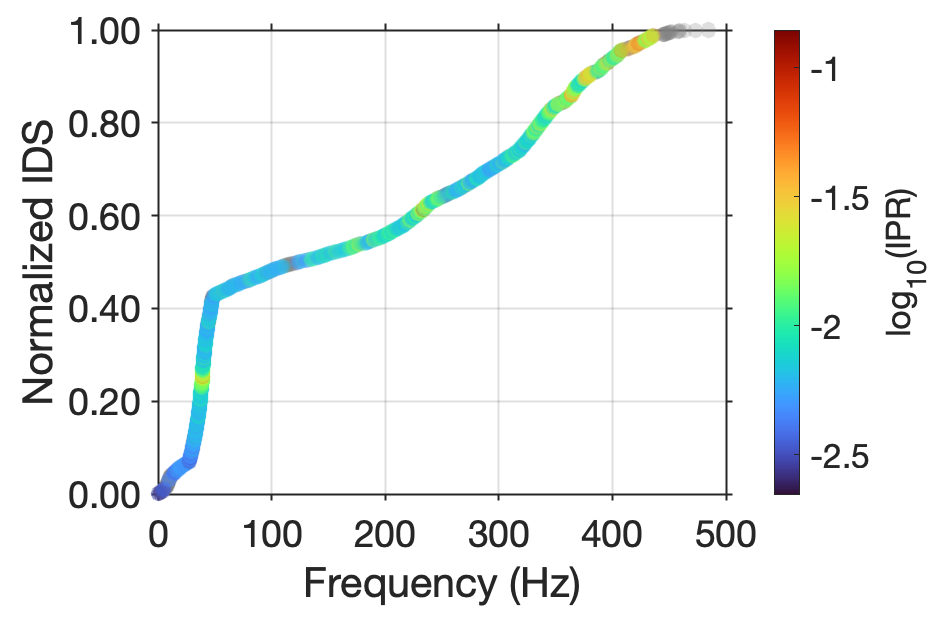}
        \caption{Penrose lattice}
        \label{fig:penrose_ids}
    \end{subfigure}
    \hfill
    \begin{subfigure}[t]{0.48\linewidth}
        \centering
        \includegraphics[width=\linewidth]{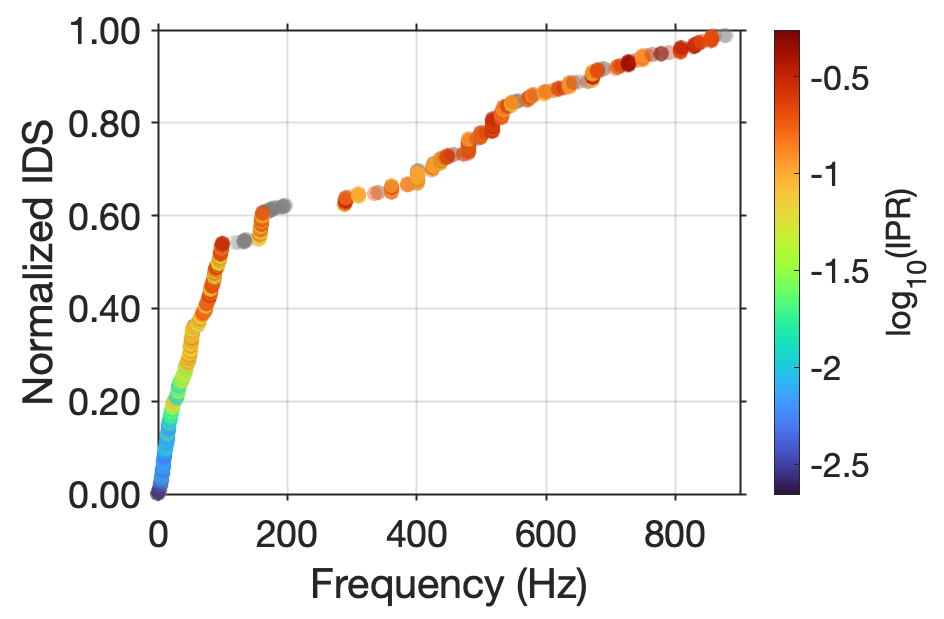}
        \caption{Hat lattice}
        \label{fig:hat_ids}
    \end{subfigure}

    \caption{Normalized integrated density of states for the
    Penrose and Hat lattices. Colors indicate localization strength quantified by
    $\log_{10}(\mathrm{IPR})$. Grey markers represent modes with strong localization dominated by boundary nodes which is not of interest.}
    \label{fig:ids_comparison}
\end{figure}

To understand the overall spectral distribution of eigenmodes and their individual behavior, we examine the normalized integrated density of states (IDS), which gives the fraction of modes below a prescribed frequency:
\begin{equation}
\mathrm{IDS}(f) = \frac{1}{N_{\mathrm{m}}}
\sum_{j=1}^{N_{\mathrm{m}}} \mathbf{1}_{\{f_j \leq f\}},
\end{equation}
where $N_{\mathrm{m}}$ is the total number of modes and subscript~$j$ denotes mode indexing.
The IDS curves for the two studied quasicrystalline lattices are shown in \cref{fig:ids_comparison}.
As a spectral counting visualization, the IDS plots reveal intervals without eigenfrequencies (flat zones) as well as closely spaced or degenerate modes (vertical zones). The Penrose IDS \cref{fig:penrose_ids} exhibits relatively smooth and continuous frequency distribution while the Hat IDS \cref{fig:hat_ids} show various spectral gaps and vertical jumps. Notably, the hat lattice shows a relatively large spectral gap starting around 200 Hz, which points to future research opportunities of creating frequency band gaps, but is not in the scope of the present work.

Typical eigenmodes, especially those in the lower frequency range, are extended bulk modes representing structural oscillation, which are mostly seen in all types of common lattices and are not of particular interest. A unique possibility for quasicrystalline architectures is the existence of localized modes where energy is concentrated in a spatially confined cluster, due to destructive interference from specific local geometries and mechanical coupling patterns. To reveal the localized modes, we compute the mass-weighted inverse participation ratio (IPR) for each mode as:
\begin{equation}
\mathrm{IPR}_j=\sum_i(w_i^{(j)})^2/\bigl(\sum_i w_i^{(j)}\bigr)^2.
\end{equation}
The nodal weight is defined as 
\begin{equation}
w_i^{(j)}=m_i\bigl(|u_{x,i}^{(j)}|^2+|u_{y,i}^{(j)}|^2\bigr)+J_i |\theta_i^{(j)}|^2,
\end{equation}
where $u_{x,i}^{(j)}$, $u_{y,i}^{(j)}$, and $\theta_i^{(j)}$ are the nodal DOFs at node $i$. For a structure containing $N_{\mathrm n}$ nodes, uniform nodal weights gives $\mathrm{IPR}=1/N_{\mathrm n}$, whereas concentrated motion at a single node yields $\mathrm{IPR}=1$. Therefore, larger IPR values indicate stronger spatial concentration of translational motion. The IPR values for each computed eigenmode is visualized in log scale by scatter colors in \cref{fig:ids_comparison}. Both systems possess higher IPR modes toward the higher frequency end. However, the Hat lattice shows substantially more localized modes with higher IPR values than the Penrose.

\subsection{Localized eigen-modes}
\begin{figure}[t]
    \centering
    \begin{subfigure}[t]{0.49\linewidth}
        \centering
        \includegraphics[width=\linewidth]{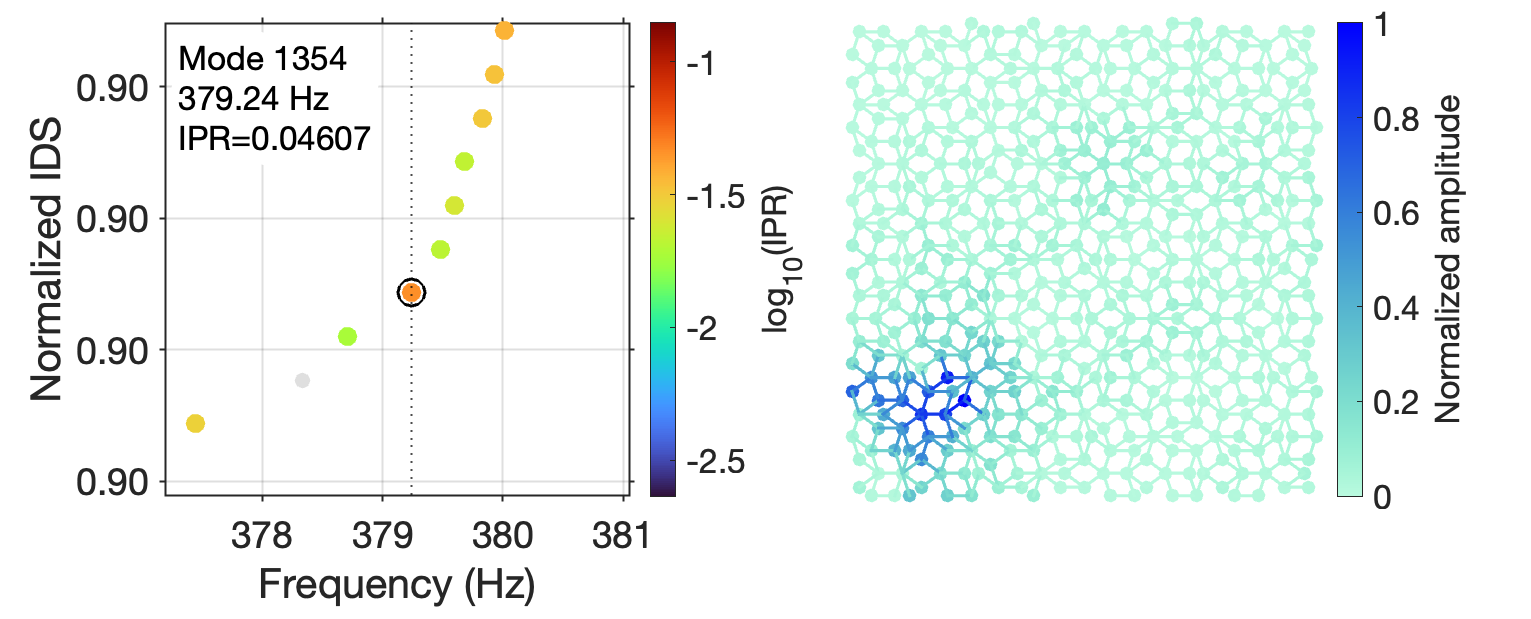}
        \caption{}
        \label{fig:penrose_mode_a}
    \end{subfigure}
    \hfill
    \begin{subfigure}[t]{0.49\linewidth}
        \centering
        \includegraphics[width=\linewidth]{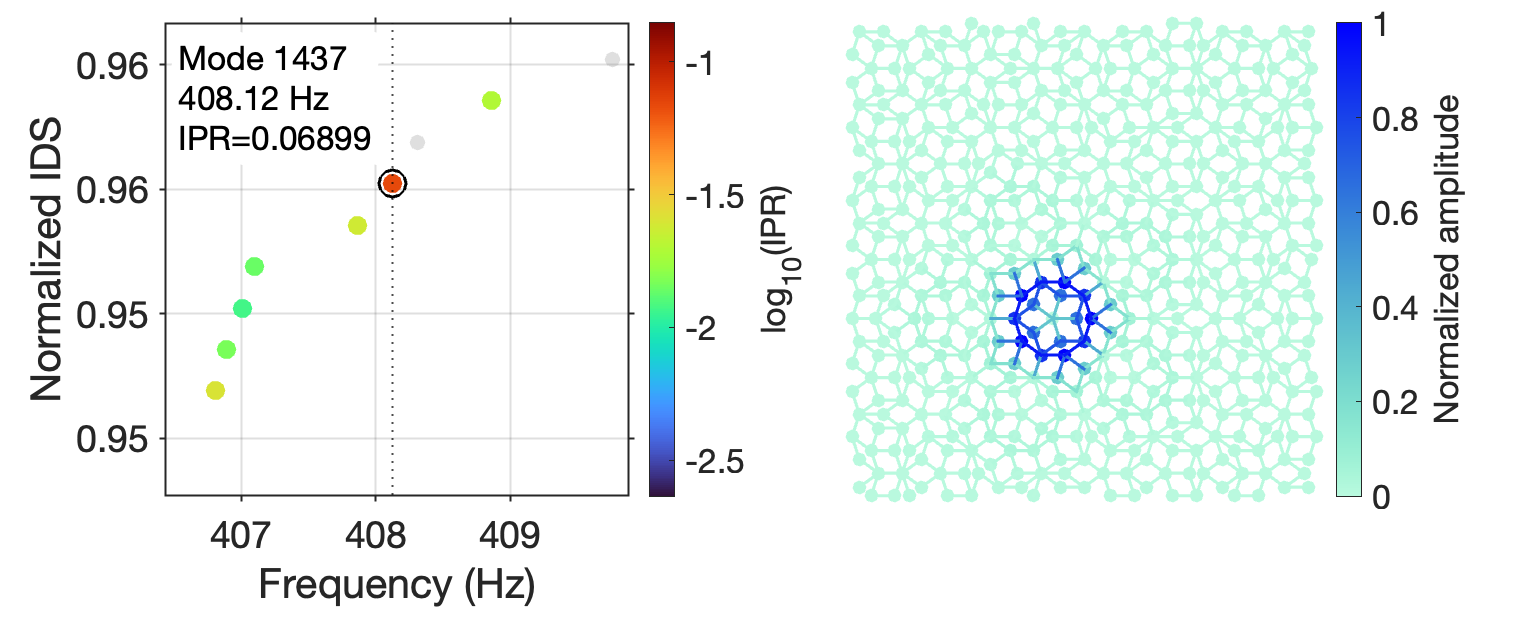}
        \caption{}
        \label{fig:penrose_mode_b}
    \end{subfigure}

    \par\medskip

    \begin{subfigure}[t]{0.49\linewidth}
        \centering
        \includegraphics[width=\linewidth]{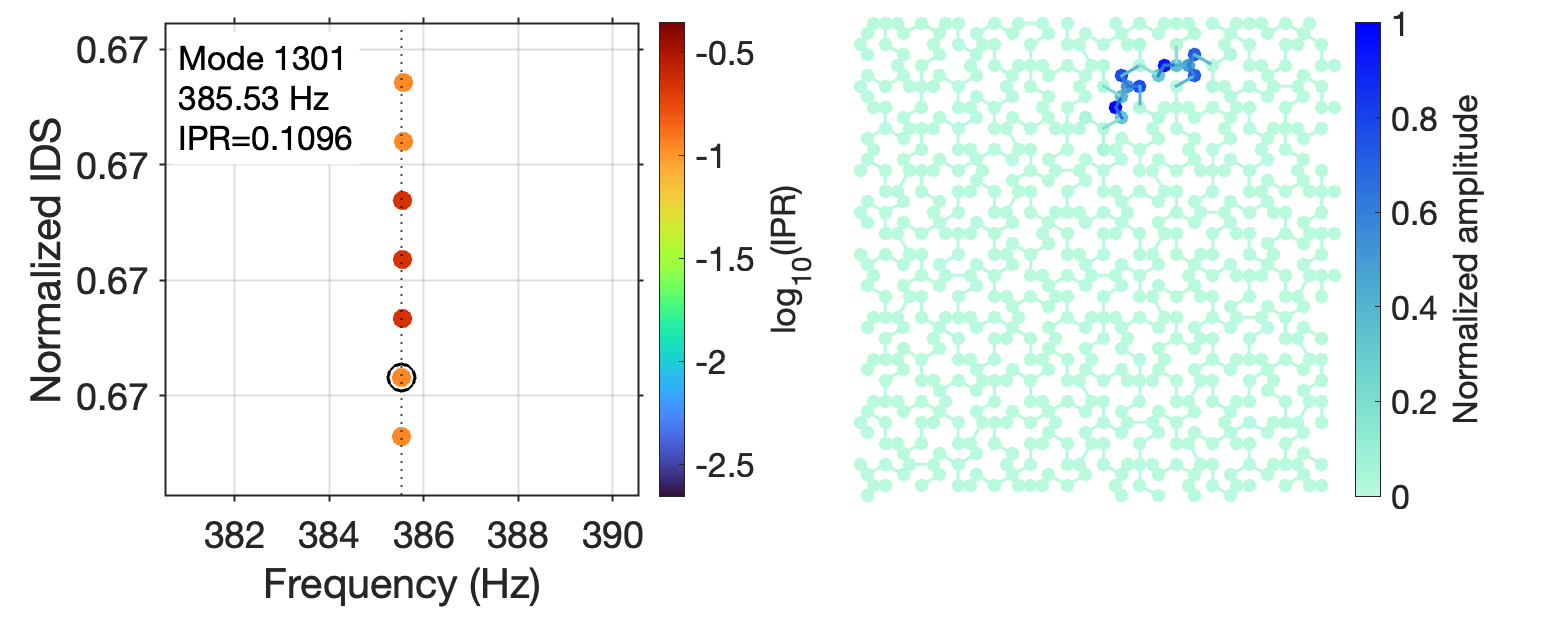}
        \caption{}
        \label{fig:hat_mode_a}
    \end{subfigure}
    \hfill
    \begin{subfigure}[t]{0.49\linewidth}
        \centering
        \includegraphics[width=\linewidth]{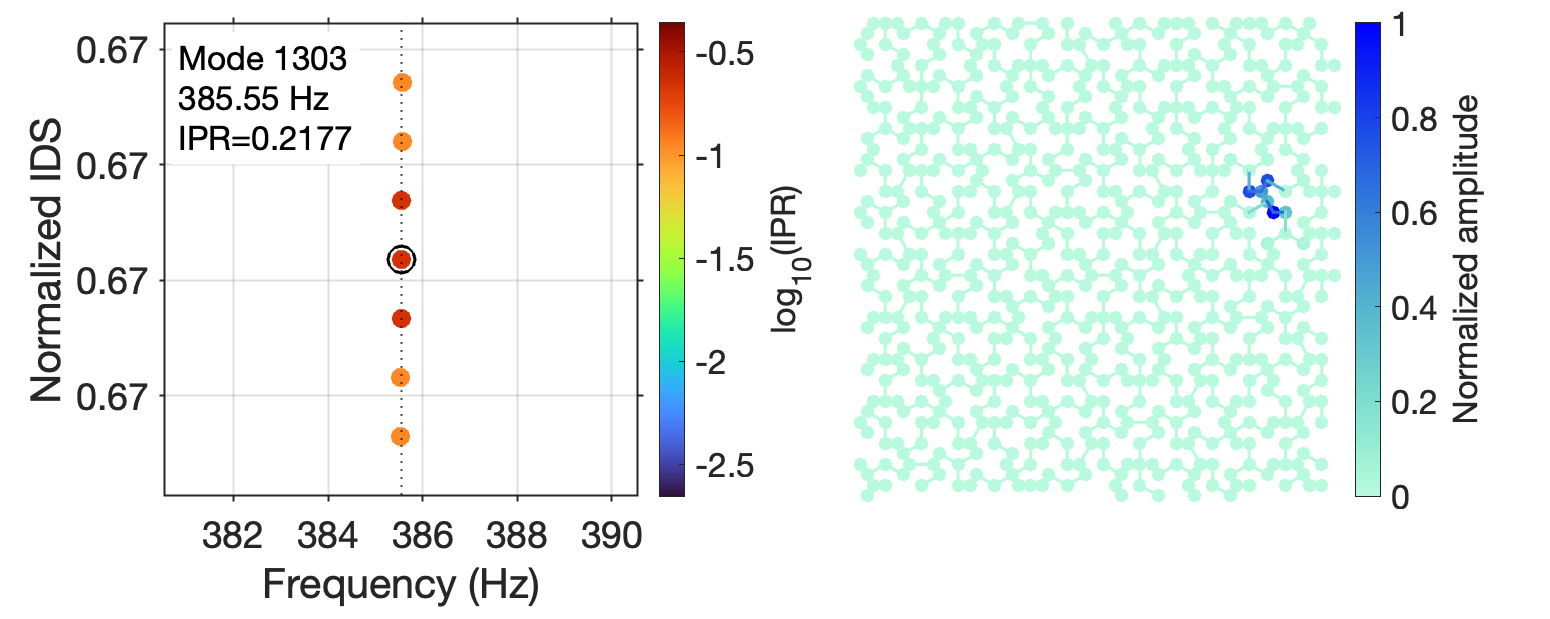}
        \caption{}
        \label{fig:hat_mode_b}
    \end{subfigure}

    \caption{Selected vibrational modes of the Penrose lattice
    (top row) and Hat lattice (bottom row) with high IPR factors.
    Each panel shows the local normalized IDS near the shown mode and the corresponding mode shape amplitude. Note the multiplicity of a cluster of high IPR modes in the case of Hat lattice with essentially same frequency.}
    \label{fig:selected_modes}
\end{figure}

To examine the localized modes and understand their behaviors, representative high-IPR modes in both systems are selected and visualized in \cref{fig:selected_modes}. For each mode, we use color contours to visualize the normalized translational amplitude at each node. A local IDS plot of nearby frequency range is presented as well. Since the overall purpose is to understand dynamic behaviors of the underlying quasicrystalline lattices, which infinitely span the 2D plane, certain modes in the current finite systems that are associated with localization in the boundary zones are neglected and shown in grey color.

The Penrose modes at 379.24 Hz \cref{fig:penrose_mode_a} and 408.12 Hz \cref{fig:penrose_mode_b} both exhibit translational motion concentrated within small spatial clusters, with near-zero amplitudes throughout the surrounding network. The Hat modes at 385.53 Hz and 385.55 Hz occur with much higher IPR (fewer active nodes). A tightly clustered group of eigenfrequencies can be seen in the Hat IDS, represented by the nearly vertical sequence of points, indicating a 7-fold degeneracy from mode 1300 to mode 1306. Despite their nearly coincident eigenfrequencies, the corresponding eigenvectors remain linearly independent and span a seven-dimensional modal subspace, as evidenced by the distinct mode shapes in \cref{fig:hat_mode_a} and \cref{fig:hat_mode_b}. Notably, the Hat mode 1301 and 1303 appear to share the same shape in their respective resonant units, which is referred to as motifs in this work. The motifs show compact localized resonance at the same frequency, and have identical local geometry, while their surrounding environment and orientation differ. These observations motivate further examination of the underlying local motifs to explain the generated compact states and spectral degeneracy.

Comparing the several selected Penrose and Hat eigenmodes in \cref{fig:selected_modes}, it is observed that while compact localization can exist in both architectures, the Hat lattices allow for smaller sized localized motifs, i.e., more compact then Penrose. A simple statistical analysis is performed for the vibrational modes between 300 and 500 Hz for Penrose and Hat samples. The modes with high localization behaviors are identified by applying a threshold of mass-weighted translational IPR greater than 0.05. 
Further, a geometrical boundary zone is defined using strips extending 20\% of the sample dimensions inward from the edges of the bounding box. We define \(B_{\mathrm{rel}}\) for each mode as the ratio of mass normalized portion of kinetic energy associated with nodes in the boundary region to that of all the nodes and retain modes satisfying \(B_{\mathrm{rel}}\leq2\), although 
a value of~$B_{rel}$ greater than one indicates boundary-dominant modes, which arise from specific sample window selection and are not of interest.
The qualifying modes are sorted by frequency and grouped into frequency clusters whenever the gap between consecutive qualifying modes do not exceed 0.5 Hz. An isolated mode is counted as a single cluster. Under these criteria, the Penrose sample exhibits 41 high-IPR modes distributed across 38 frequency clusters, whereas the Hat sample has 265 high-IPR modes across 25 clusters. The qualifying Penrose modes are predominantly isolated in frequency, with at least 35 of the 38 clusters containing only a single mode. The Hat sample contains more qualifying modes and a higher average number of modes per frequency cluster. This finding suggests that localized motifs in Penrose are in general larger in size compared to those in Einstein Hat, therefore reducing the spatial occurrences and frequency multiplicity. The resonant motifs in Penrose is also more prone to boundary cropping, rendering incomplete motif placements near the domain boundaries. Such findings corroborate with the fact that the Penrose IDS profile appears smoother and more continuous than that of the Hat lattice.

\begin{figure}[htbp]
    \centering
    \includegraphics[width=0.4\linewidth]{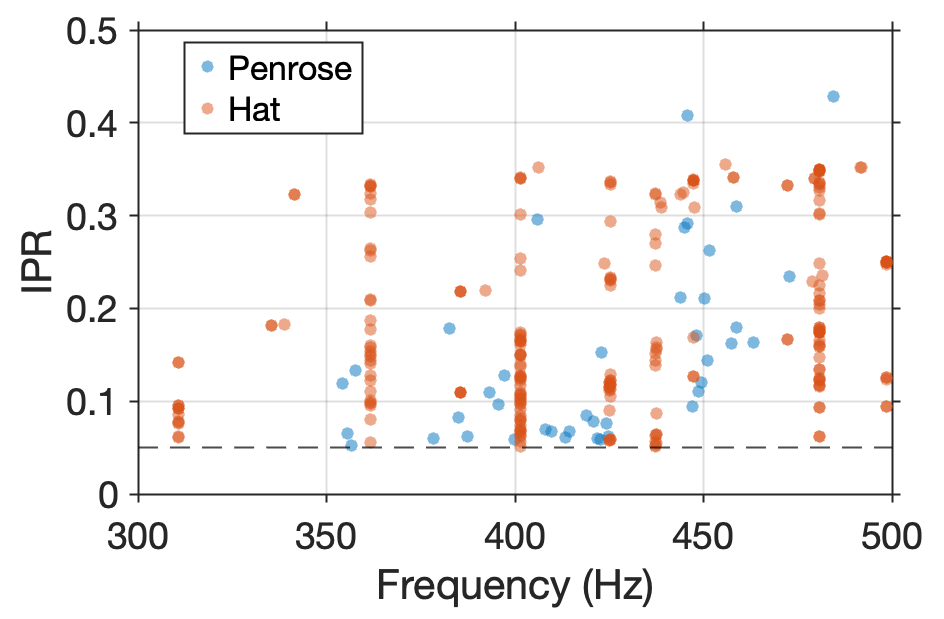}
    \caption{IPR versus eigenfrequency for high-IPR modes in the
    Penrose (blue) and Hat (orange) lattices. Each marker represents
    one mode. The dashed horizontal line indicates the IPR
    selection threshold.}
    \label{fig:ipr_freq_dist}
\end{figure}

Although the examples presented here use specific realizations of beam networks, we note that the existence of localized states is not restricted to this setting. 
Compact localization can also arise in other mechanical realizations of the same QC geometries used here. For example, material properties and nodal mass distributions can be assigned differently. In such cases, the motif geometry and resonance frequencies will differ from those presented here. Therefore, an investigation of the formation mechanism of these localized states is needed for understanding the compact localization across different mechanical realizations.

\section{Compact localization} \label{sec:local}

\subsection{Localization mechanism}
The strongly localized eigenmodes identified in both lattices confine motion within small structural motifs, with zero or near-zero amplitudes in the surrounding network. These patterns are consistent with compact localized states (CLSs), in which one observe strictly finite spatial support, while weak exterior tails indicate approximate compact localization \cite{maimaiti_universal_2019,karki_non-singular_2023}. Mechanically, such confinement requires both dynamic equilibrium within the motif and cancellation of loads transmitted to the surrounding network. For motifs whose mechanical couplings preserve suitable local symmetries, this cancellation can be interpreted through symmetry-based partitioning of the discrete operator \cite{rontgen_compact_2018}, which is not applicable to the studied systems here.
To explain the CLS, one can rewrite the governing equation \cref{eq:eigen} by partitioning the system nodes into three sets:
the core ($c$), the surrounding ring ($r$), and the outer
region ($o$). The core DOFs belong to all nodes that exhibit finite amplitudes, which connect with each other in spatial groups and represent the motif internal nodes. The ring contains all surrounding nodes that are directly connected to the core and have (near) zero amplitude in the eigenvectors. Ring nodes serve as the interface connecting an enclosed motif to the outer environment. The outer nodes are non-resonating and reside outside of the motifs.
The free-vibration eigenvalue problem becomes
\begin{equation}
\begin{bmatrix}
\mathbf{K}_{cc} & \mathbf{K}_{cr} & \mathbf{0} \\
\mathbf{K}_{rc} & \mathbf{K}_{rr} & \mathbf{K}_{ro} \\
\mathbf{0} & \mathbf{K}_{or} & \mathbf{K}_{oo}
\end{bmatrix}
\begin{bmatrix}
\mathbf{u}_c \\ \mathbf{u}_r \\ \mathbf{u}_o
\end{bmatrix}
-
\omega^2
\begin{bmatrix}
\mathbf{M}_{cc} & \mathbf{0} & \mathbf{0} \\
\mathbf{0} & \mathbf{M}_{rr} & \mathbf{0} \\
\mathbf{0} & \mathbf{0} & \mathbf{M}_{oo}
\end{bmatrix}
\begin{bmatrix}
\mathbf{u}_c \\ \mathbf{u}_r \\ \mathbf{u}_o
\end{bmatrix}=\vec{0},
\label{eq:partitioned_eigenproblem}
\end{equation}
where the off-diagonal blocks in~$\vec{K}$ represent stiffness coupling between nodes of different groups. As the ring nodes completely surround the core, the core nodes have zero coupling with the outer environment~$\vec{K}_{co}=\vec{K}_{oc}=\vec{0}$.
A compact localized state has
$\mathbf{u}_c \neq \mathbf{0}$ and
$\mathbf{u}_r = \mathbf{u}_o = \mathbf{0}$,
where each nodal displacement vector includes both
translations and rotation. Then \cref{eq:partitioned_eigenproblem} becomes
\begin{equation}
\begin{bmatrix}
\mathbf{K}_{cc} & \mathbf{K}_{cr} \\
\mathbf{K}_{rc} & \mathbf{K}_{rr} 
\end{bmatrix}
\begin{bmatrix}
\mathbf{u}_c \\ \mathbf{0}
\end{bmatrix}
-
\omega^2_{\mathrm{CLS}}
\begin{bmatrix}
\mathbf{M}_{cc} & \mathbf{0}\\
\mathbf{0} & \mathbf{M}_{rr} 
\end{bmatrix}
\begin{bmatrix}
\mathbf{u}_c \\ \mathbf{0} 
\end{bmatrix}=\vec{0},
\end{equation}
i.e.,
\begin{align}
\vec{K}_{cc}\vec{u}_c-\omega^2_{\mathrm{CLS}}\vec{M}_{cc}\vec{u}_c&=\vec{0},
\label{eq:core_equilibrium}\\
\mathbf{K}_{rc}\mathbf{u}_c &= \mathbf{0}
.
\label{eq:ring_cancellation}
\end{align}
The first condition \cref{eq:core_equilibrium} describes internal dynamics of an isolated motif. At the CLS frequency, the interfacial cancellation condition \cref{eq:ring_cancellation} indicates that the specific local architecture produces destructive interference so that zero coupling load is generated between the core and the ring, thereby decoupling the motif with its outer environment. The existence of CLS is therefore only determined by motif internal structure~$\vec{K}_{cc}$,~$\vec{K}_{rc}$, and~$\vec{M}_{cc}$, and is independent of a motif's outer environment. An eigenvector of core~$\vec{u}_c$ coincides with the null vector of the ring-core stiffness coupling matrix~$\vec{K}_{rc}$, making the eigenmode compactly localized. The local eigen motion of a motif then becomes the dominant component, or the only non-zero component in the global eigenvector, i.e., the vector~$[\vec{u_c},\vec{0},\vec{0}]^\mathrm{T}$ automatically becomes an eigenvector of the global structure, and the local motif eigenfrequency~$\omega_{\mathrm{CLS}}$ will be inherited or promoted to become the eigenfrequency of the global structure. 
If multiple spatial occurrences of the same motif exist in the domain, then each motif placement will generate its own CLS dimension, and together the~$m$ motifs will create a degenerate subspace spanned by~$m$ distinct CLS eigenvectors.
Further, even if the system alters its properties outside of a motif, the global structure still possesses an eigenmode at the exact same frequency as long as the local motif is intact.
Such an independent behavior motivates the transfer of motifs for broader design possibilities beyond QC architectures, for which examples will be briefly discussed in \cref{sec:transfer}.

\begin{figure}[htbp]
    \centering
    \newcommand{\panelheight}{3.3cm} 

    \begin{subfigure}[b]{0.3\linewidth}
        \centering
        \includegraphics[height=\panelheight]
            {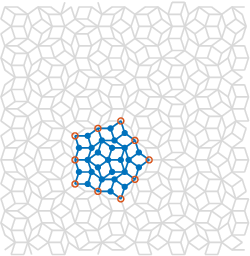}
        \caption{Motif placements.}
        \label{fig:penrose-placement}
    \end{subfigure}\hfill
    \begin{subfigure}[b]{0.3\linewidth}
        \centering
        \includegraphics[height=\panelheight]
            {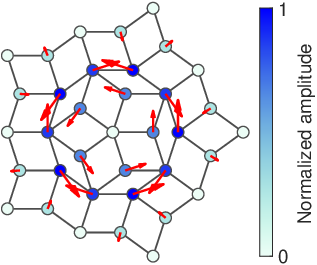}
        \caption{Motif local state.}
        \label{fig:penrose-state}
    \end{subfigure}\hfill
    \begin{subfigure}[b]{0.4\linewidth}
        \centering
        \includegraphics[height=\panelheight]
            {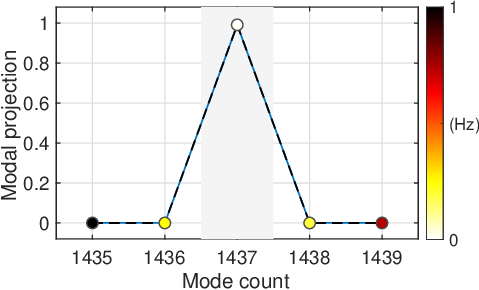}
        \caption{Modal projection.}
        \label{fig:penrose-weight}
    \end{subfigure}

    \caption{Penrose lattice motif at
        $f_{\mathrm{target}}=408.12\,\mathrm{Hz}$. (a) placement of the identified motif, with solid blue markers indicating core nodes and hollow orange markers indicate ring nodes. (b) motif mode shape. Transparency is added to nodal colors with lighter color indicating lower amplitude. (c) Projected motif weight in the nearby global eigenmodes showing mode 1437 dominated by the localized motif, and the color indicates absolute frequency difference from the target frequency.}
    \label{fig:penrose-408p12}
\end{figure}

To illustrate the motif occurrence and its local cancellation, we pick the Penrose state at 408.12 Hz from \cref{fig:penrose_mode_b}, which appears with no degeneracy and only has a single motif occurrence within the domain. \Cref{fig:penrose-placement} shows the placement of the active resonant motif comprised of active nodes, distinguishing the core (solid nodes) from the surrounding cancellation ring (hollow nodes) and outer region. 
The motif mode shape is visualized in \cref{fig:penrose-state} with color indicating normalized translational motion. The defined ring nodes possess zero displacement amplitude, therefore isolating the core motion from environment and creating a localized state. \Cref{fig:penrose-weight} shows the mass-weighted projection of nearby global eigenmodes (of the full Penrose lattice) onto the local motif space \cref{fig:penrose-state}, with colorbar indicating the absolute frequency difference from the target frequency of 408.12 Hz. The projection is close to unity for mode 1437 and negligible for the displayed neighboring modes, demonstrating a strong correspondence between the extracted local state and the selected global eigenmode. The number of qualified CLS modes exactly agrees with the number of motif spatial occurrence, which is one in this example. 

To validate that the identified motif qualifies for generating a CLS, the two conditions are tested based on \cref{eq:core_equilibrium} and \cref{eq:ring_cancellation}. We define two errors~$R_1$ and~$R_2$, as the L2 norms of computed residuals of the RHS of the two conditions, respectively. The two residual errors are further normalized:
\begin{equation}
\begin{aligned}
R_1 &=
\frac{
\left\|(\mathbf{K}_{cc}-\omega_{\mathrm{CLS}}^2\mathbf{M}_{cc})\mathbf{u}_c\right\|_2
}{
\left\|\mathbf{K}_{cc}\mathbf{u}_c\right\|_2
+\omega_{\mathrm{CLS}}^2\left\|\mathbf{M}_{cc}\mathbf{u}_c\right\|_2
},
\\[6pt]
R_2 &=
\frac{
\left\|\mathbf{K}_{rc}\mathbf{u}_c\right\|_2
}{
\left\|\mathbf{K}_{cc}\mathbf{u}_c\right\|_2
+\omega_{\mathrm{CLS}}^2\left\|\mathbf{M}_{cc}\mathbf{u}_c\right\|_2
}.
\end{aligned}
\end{equation}
For this example, the residuals are~$R_1=0.00434$ and~$R_2=0.0124$, indicating numerically satisfied local motion and interface cancellations. These small residuals are expected due to finite numerical precision and physical leakage, particularly in the Penrose lattice because of its larger-sized motifs. 
Compared with the Hat examples, the Penrose state examined here involves a larger resonant cluster and exhibits more pronounced spatial tails. This behavior indicates approximate interface cancellation leaving weak coupling to the surrounding lattice. The more spatially distributed resonance pattern (with weak surrounding tails) in the Penrose examples may be due to its nodal connectivity, as each node connects to more beams than in the Hat lattice, providing additional potential coupling paths. Therefore a localized state may require coordinated force and moment cancellation over a larger cluster of nodes.  Nevertheless, the full associated global state at (408.12 Hz) retains approximately (99.21\%) of its total kinetic energy in the selected core. The extended tails therefore coexist with strong spatial confinement.
We find that the cancellation residual~$R_2$ in this case can be further reduced by expanding the selected motif domain to include additional nodes. However, a larger sized selection is not necessary as the additional nodes account for negligible amount of energy, and make the motif appearance less compact.


\subsection{Motif Extraction}

The boundary-decoupled nature of CLS motivates the identification and extraction of structural motifs that generate such localized states. By isolating the local relevant geometry, motif extraction allows for analysis connecting the observed localized modes to their underlying confinement mechanism. Further, the extracted CLS-generating motifs together serve as a collection, or a library, that can provide transferrable building blocks for predicting and designing localization in other architectures.
With extensive prior study on Penrose-based mechanical architectures \cite{stenull_penrose_2014,zhou_topological_2019,qi_compressive_2024}, we focus here on the Einstein Hat lattice and its localized vibration motifs. The proposed extraction approach is not restricted to the Hat geometry and can also be applied to Penrose or other quasicrystalline/aperiodic beam networks.

The motif searching and extraction procedure is as follows. First, one selects a target frequency~$\omega_t=2\pi f_t$ based on observation of degeneracy or high IPR from the computed eigenmodes. For modes with apparent degeneracy, e.g., see \cref{fig:hat_mode_a}, the mean frequency of this cluster is selected. Then, a mass-normalized dynamic matrix is introduced as
\begin{equation}
\vec{A}=\vec{M}^{-1/2}\vec{K}\vec{M}^{-1/2}-\omega^2_t\vec{I}. 
\end{equation}
The matrix~$\vec{A}$ is effectively singular at~$\omega^2_t$ as it is an eigenvalue. Then singular value decomposition (SVD) is performed on~$\vec{A}$, and the lowest~$m$ singular values are retained. In practice,~$m$ can be determined by inspecting the singular values in ascending order and retaining the cluster of small singular values before a sharp increase. This selection effectively identifies the null space dimension of~$\vec{A}$ and multiplicity of~$(\vec{K},\vec{M})$ at~$\omega_t$. For Penrose examples in \cref{fig:penrose_mode_a} and \cref{fig:penrose_mode_b}, clearly~$m=1$. For the (semi-)~degenerate group of modes from 1300 to 1306 in \cref{fig:hat_mode_a} and \cref{fig:hat_mode_b}, $m=7$ captures the apparent 7-fold degeneracy, though they are not at the exact same frequency. 
The SVD approach enables identification of the collective modal subspace associated with a narrow frequency cluster, even when the eigenfrequencies are not exactly degenerate.
Then, the~$m$ right singular vectors~$\vec{Q}\in\mathbb{C}^{3N*m}$ of~$\vec{A}$ are selected corresponding to the lowest singular values, representing the mass-normalized eigenvectors of the~$N$ nodes at the target frequency. The collected singular vectors form an orthonormal basis~$\vec{Q}^\dagger\vec{Q}=\vec{I}$ (i.e., all~$m$ modes have the same kinetic energy) and retain the collective subspace spanned by the eigenvectors of this frequency cluster, without requiring identical frequencies. The objective of using~$\vec{Q}$ is to search for highly active regions as candidates for motifs. In principle, candidate localized regions can also be identified directly from the global eigenvectors $\vec{\psi}$ in \cref{eq:eigen}, which is suitable for non-degenerate CLS modes such as in \cref{fig:penrose-408p12}. However, a degenerate eigenspace admits multiple equivalent eigenvector bases. Consequently, individual eigenvectors may contain different mixtures of motion across several motif locations, making localized patterns difficult to identify from raw individual mode shapes. We therefore evaluate the collective nodal participation of the selected vibration space~$\vec{Q}$, which is invariant under unitary changes of its mass-normalized basis. For the $i-$th node, its combined nodal participation is then given by the total kinetic energy over the~$m$ normalized modes:
\begin{equation}
\overline{T}_i
=
\frac{\omega_t^2}{4}
\sum_{k=1}^{m}
\left(
|Q_{3i-2,k}|^2+
|Q_{3i-1,k}|^2+
|Q_{3i,k}|^2
\right).
\end{equation}
The total nodal kinetic energy then provides a nodal participation map, where high-participation node clusters can be selected as candidates for motif cores. Then, each candidate core selection along with its surrounding ring nodes that have near-zero amplitude are together tested against internal dynamic balance \cref{eq:core_equilibrium} and interface cancellation \cref{eq:ring_cancellation} to verify that the remaining residuals~$R_{1,2}$ are below the applied numerical tolerance. 
Candidates that fail are rejected and retested after refining their local core node selections.  Once a valid motif substructure is identified, we further search for its additional spatial occurrences by matching the core–ring connectivity and geometry throughout the finite network, with translations, rotations, and reflections allowed in spatial copies. The candidate copies automatically possess equivalent local mechanical matrices, therefore creating additional CLS modes at the same frequency and leading to degeneracy. 

Once all motif placements are identified in the domain, one additional check is performed to ensure that at least 96\% (an ad-hoc threshold) of the total kinetic energy of each CLS mode can be accounted for by motion from all the identified motif cores. Across all studied motif cases in this work, the full associated global states actually retain more than \(99.1\%\) of their kinetic energy participation in the core. These small nonzero contributions indicate approximate confinement, and the cancellation at the motif boundary is not exact, leaving weak motion in the surrounding network. The applied numerical tolerances permit this deviation from perfect compactness. These contributions are physically interpreted as small localization tails, which is more evident in the relatively gradual spatial decay in \cref{fig:penrose_mode_a}.
Throughout the motif identification process, the numerical tolerance selection is highly data-dependent, and requires careful tuning. 
Detailed development of the node selection refinement and tolerance calibration lies beyond the focus of this work and is deferred to a separate publication.

\begin{figure}[p]
    \centering

    \begin{subfigure}[b]{0.3\linewidth}
        \centering
        \includegraphics[height=3.3cm]{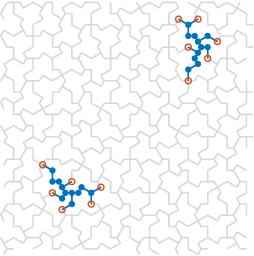}
        \caption{Placements: $335.36\,\mathrm{Hz}$.}
        \label{fig:hat-335p36-placement}
    \end{subfigure}\hfill%
    \begin{subfigure}[b]{0.3\linewidth}
        \centering
        \includegraphics[height=3.3cm]{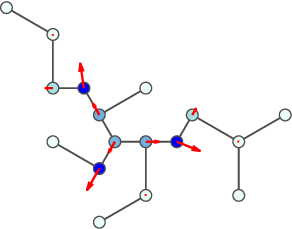}
        \caption{Motif local state.}
        \label{fig:hat-335p36-state}
    \end{subfigure}\hfill%
    \begin{subfigure}[b]{0.4\linewidth}
        \centering
        \includegraphics[height=3.3cm]{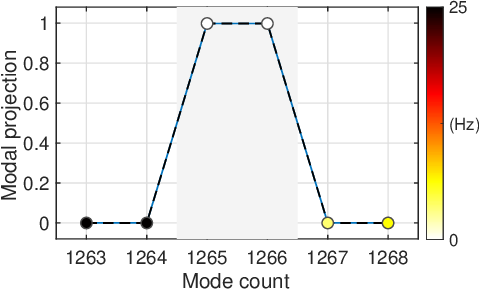}
        \caption{Modal projection.}
        \label{fig:hat-335p36-weight}
    \end{subfigure}%

    \par\vspace{2mm}

    \begin{subfigure}[b]{0.3\linewidth}
        \centering
        \includegraphics[height=3.3cm]{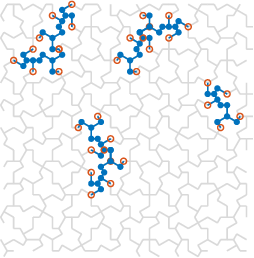}
        \caption{Placements: $385.55\,\mathrm{Hz}$.}
        \label{fig:hat-385p55-placement}
    \end{subfigure}\hfill%
    \begin{subfigure}[b]{0.3\linewidth}
        \centering
        \includegraphics[height=3.3cm]{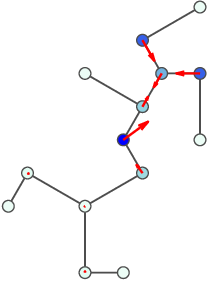}
        \caption{Motif local state.}
        \label{fig:hat-385p55-state}
    \end{subfigure}\hfill%
    \begin{subfigure}[b]{0.4\linewidth}
        \centering
        \includegraphics[height=3.3cm]{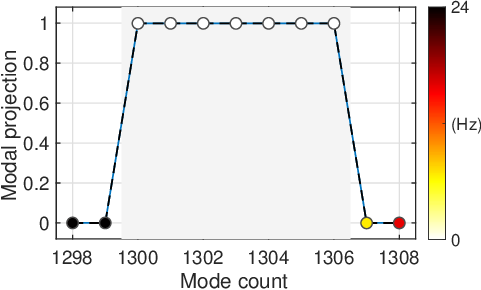}
        \caption{Modal projection.}
        \label{fig:hat-385p55-weight}
    \end{subfigure}%

    \par\vspace{2mm}

    \begin{subfigure}[b]{0.3\linewidth}
        \centering
        \includegraphics[height=3.3cm]{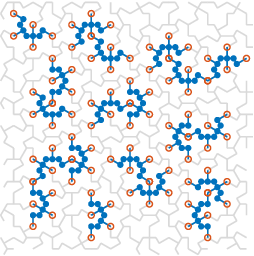}
        \caption{Placements: $437.35\,\mathrm{Hz}$.}
        \label{fig:hat-437p35-placement}
    \end{subfigure}\hfill%
    \begin{subfigure}[b]{0.3\linewidth}
        \centering
        \includegraphics[height=3.3cm]{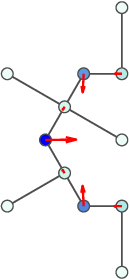}
        \caption{Motif local state.}
        \label{fig:hat-437p35-state}
    \end{subfigure}\hfill%
    \begin{subfigure}[b]{0.4\linewidth}
        \centering
        \includegraphics[height=3.3cm]{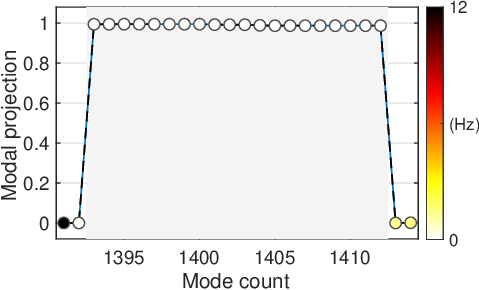}
        \caption{Modal projection.}
        \label{fig:hat-437p35-weight}
    \end{subfigure}%

    \par\vspace{2mm}

    \begin{subfigure}[b]{0.3\linewidth}
        \centering
        \includegraphics[height=3.3cm]{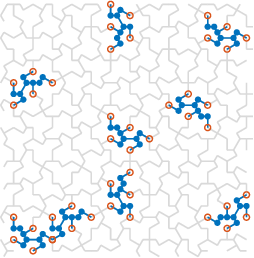}
        \caption{Placements: $447.31\,\mathrm{Hz}$.}
        \label{fig:hat-447p31-placement}
    \end{subfigure}\hfill%
    \begin{subfigure}[b]{0.3\linewidth}
        \centering
        \includegraphics[height=3.3cm]{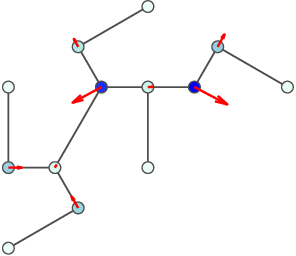}
        \caption{Motif local state.}
        \label{fig:hat-447p31-state}
    \end{subfigure}\hfill%
    \begin{subfigure}[b]{0.4\linewidth}
        \centering
        \includegraphics[height=3.3cm]{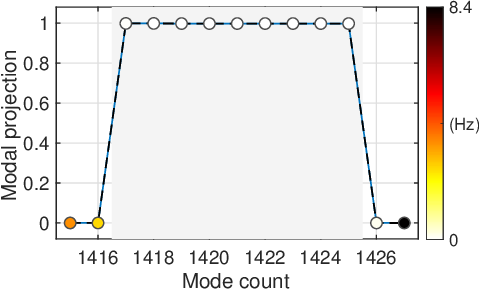}
        \caption{Modal projection.}
        \label{fig:hat-447p31-weight}
    \end{subfigure}%

    \par\vspace{2mm}

    \begin{subfigure}[b]{0.3\linewidth}
        \centering
        \includegraphics[height=3.3cm]{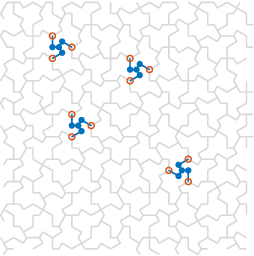}
        \caption{Placements: $472.17\,\mathrm{Hz}$.}
        \label{fig:hat-472p17-placement}
    \end{subfigure}\hfill%
    \begin{subfigure}[b]{0.3\linewidth}
        \centering
        \includegraphics[height=3.3cm]{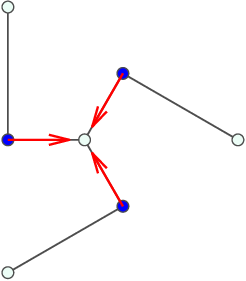}
        \caption{Motif local state.}
        \label{fig:hat-472p17-state}
    \end{subfigure}\hfill%
    \begin{subfigure}[b]{0.4\linewidth}
        \centering
        \includegraphics[height=3.3cm]{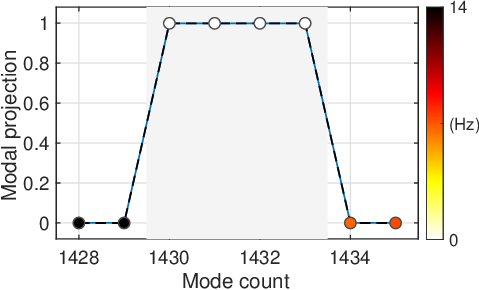}
        \caption{Modal projection.}
        \label{fig:hat-472p17-weight}
    \end{subfigure}%

    \caption{Hat lattice motifs ordered by increasing target frequency,
        collected from a hat sample with~$a=20$ m.
        Each row shows motif placements (left), the saved local state
        (middle), where the nodal scatter color darkness indicates
        translational amplitude, and modal projection weights (right).
        Marker colors in the right column indicate the absolute
        frequency difference from the target, $|\Delta f|$.}
    \label{fig:hat-motifs}
\end{figure}

\begin{figure}[htbp]
    \centering
    \newcommand{\panelheight}{4.5cm}

    \begin{subfigure}[b]{0.3\linewidth}
        \centering
        \includegraphics[height=\panelheight]
            {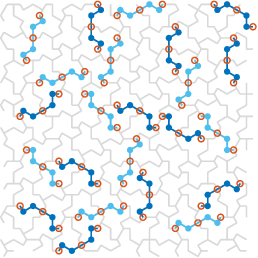}
        \caption{Motif placements.}
        \label{fig:hat-498p52-placement}
    \end{subfigure}\hfill
    \begin{subfigure}[b]{0.3\linewidth}
        \centering
        \includegraphics[height=\panelheight]
            {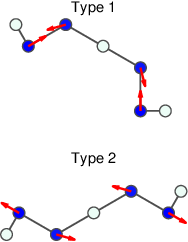}
        \caption{Saved local states.}
        \label{fig:hat-498p52-states}
    \end{subfigure}\hfill
    \begin{subfigure}[b]{0.4\linewidth}
        \centering
        \includegraphics[height=\panelheight]
            {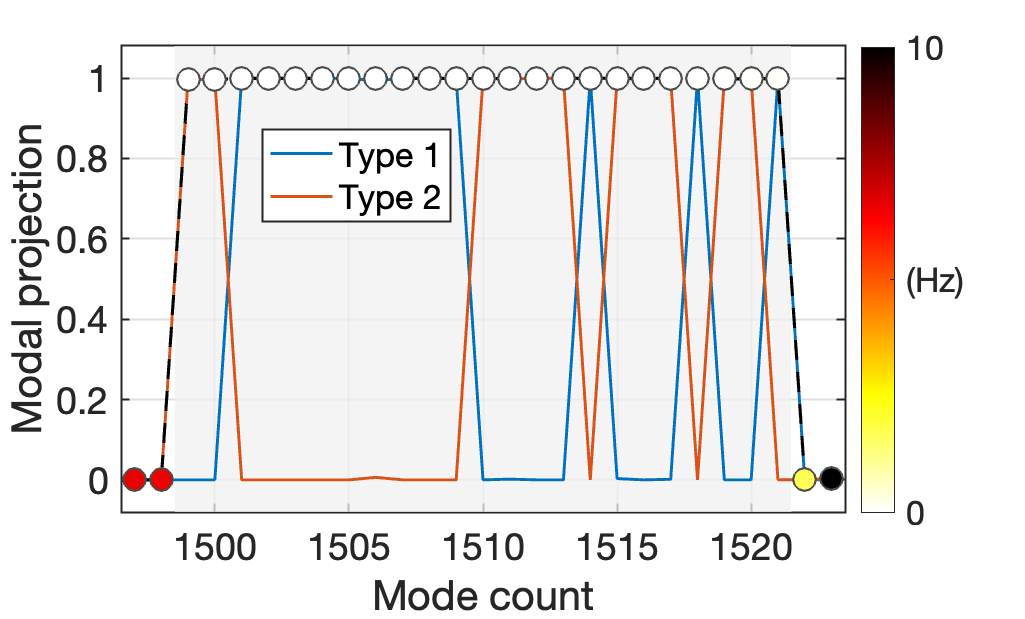}
        \caption{Modal projection.}
        \label{fig:hat-498p52-weight}
    \end{subfigure}

    \caption{Two motif types in the Hat lattice at
        $f_{\mathrm{target}}=498.52\,\mathrm{Hz}$.}
    \label{fig:hat-498p52}
\end{figure}

The motif extraction process is applied to the Hat lattice for a few representative high IPR modes. All extracted motif results are summarized in \cref{tab:r1-r2} and visually presented in \cref{fig:hat-motifs} and \cref{fig:hat-498p52}. Each row shows the motif spatial occurrence, local state, and modal projection onto nearby modes.

Each extracted motif exhibits distinct geometrical connectivity, and near zero motion at their outer ring nodes. The motif plot show all complete placements of the identified motif, including their core (solid) and ring (hollow) nodes, offering the count of its spatial occurrence. 
Contrary to an intuitive expectation that smaller motifs should occur more frequently, the left panels show no clear dependence of motif occurrence count on spatial size. Such occurrence statistics may stem from the hierarchical tiling rules of the QC geometry \cite{Maz2023,Baake2025}. Therefore, each motif requires its own patch-level counting analysis, which will be briefly discussed in \cref{sec:predict}.
Nevertheless, the number of spatial occurrence exactly agrees with the corresponding spectral multiplicity~$m$, as evidenced by the right panels. 
The modal projection shown in the right panels highlights the qualified CLS modes out of the entire global spectrum. The modal projection represents fraction of total kinetic energy explained by the combined motif states from all spatial repeats. For mode~$j$ of the global lattice structure, its eigenvector is normalized by~$\vec{\psi}_j^\dagger \vec{M}\vec{\psi}_j=1$. One can also construct a motif-dominant global mode~$\vec{U}_i$ from the~$i$-th spatial repetition of the degenerate state:
\begin{equation}
\vec{U}_i=\begin{bmatrix}
0&\dots&\vec{u}_c^i&\dots&0
\end{bmatrix}^{\mathsf{T}}
\end{equation}
where~$\vec{u}^i_c$ is the compact local state assigned to the core nodes for the $i$-th placement, with rotation and reflection operations as necessary. Since motifs occupy distinct spatial locations, such motif-populated global mode is naturally orthogonal:~$\vec{U}^\dagger_i \vec{M}\vec{U}_{i'\neq i}=0$, provided that different motif copies do not overlap in their core nodes. The motif-dominant modes are also normalized so that~$\vec{U}_i^\dagger \vec{M}\vec{U}_i=1$.
Each motif family's modal projection onto the~$j$-th global eigenmode is then computed by
\begin{equation}
P_j=\sum_{i=1}^m\left(\vec{U}_i^\dagger \vec{M} \vec{\psi}_j\right)^2,
\end{equation}
giving a direct measure of global mode weight onto the combined span of all motifs. A value of~$P_j$ close to one indicates modal motion fully explained by spatially repeated motif states, while a value close to zero means no active motif participation. In the right panels of \cref{fig:hat-motifs}, the number of qualified, motif-dominant modes all form spectral clusters, with the mode count exactly agreeing with the respective motif's spatial occurrence shown in the left panels. Further, we denote the absolute frequency difference between each global mode and the target frequency, which is the nominal motif resonance frequency, as scatter color in the modal projection figures. Near exact frequency agreement is observed for all the qualified modes.

Out of the studied localized motifs, one noteworthy example occurs at 498.52 Hz and is shown in \cref{fig:hat-498p52}. Two geometrically-distinct motif families co-exist at the same frequency, see \cref{fig:hat-498p52-states}, together spanning a 23-dimensional subspace where 12 directions are explained by type 1 motifs, and the rest 11 dimensions are created by type 2 motifs. The placement count of each individual type \cref{fig:hat-498p52-placement} agrees with the number of dominant modes corresponding to each type in \cref{fig:hat-498p52-weight}.

\begin{table}[htbp]
    \centering
       \caption{Extracted Hat motif summary: occurrence, subspace dimension, and internal ($R_1$)
    and cancellation ($R_2$) values.}
    \label{tab:r1-r2}
    \begin{tabular}{lrrrr}
        \hline
        Nominal frequency (Hz) & Occurrence & Dimension & $R_1$ (internal) & $R_2$ (cancellation) \\
        \hline
        335.36          & 2& 2& 0.00361  & 0.00318 \\
        385.55          & 7& 7& 0.00321  & 0.00147 \\
        437.35          & 20& 20& 0.00646  & 0.00450 \\
        447.31          & 9& 9& 0.00355  & 0.00267 \\
        472.17          & 4& 4& 0.000106 & 0.00105 \\
        498.52 (Type 1) & 12& 12& 0.000200 & 0.00294 \\
        498.52 (Type 2) & 11&11 & 0.000200 & 0.00290 \\
        \hline
    \end{tabular}
\end{table}

\subsection{Motif applications and impact}

From the analyzed localized motifs, we emphasize that the observed exact agreements between spatial occurrence count and spectral degeneracy, and between actual global mode frequency and nominal motif resonance frequency, are particularly of interest and have two important implications. First, from the mathematical and computational point of view, the knowledge of extracted motifs enables construction of sparse, motif-dominant global eigenvectors, which can be used to diagonalize the system matrices at the nominal motif frequency, without performing actual eigen computation. This directly enables prediction of frequency, multiplicity, and eigenvector behavior without solving the eigen problem. Second, from a physical application perspective, the fact that the motif-dominant eigenvectors are mostly populated with zero values means that CLS is independent of the non-motif host structure, and CLS can be engineered by transferring the motifs into arbitrary host medium to prescribe desired localization behavior (frequency, location, multiplicity),
therefore providing predictable local resonances and their multiplicity in a periodic/aperiodic mechanical network.  Examples of these potential applications are given in the following sections. 











\section{Spectral prediction based on extracted motifs} \label{sec:predict}

A particular computational challenge for QC architectures lies in the geometrical variability across different sample windows or domains. Since there is no repeating periodic unit, their effective properties must be assessed over a clearly specified sampling domain, demanding heavy computational efforts, especially for large-sized domains. However, for the interest of eigenfrequency and mode shapes, which are of prime importance for dynamic applications, the knowledge of motifs can provide a computational short cut.
As presented in the previous section, an  QC domain is expected to produce eigenmodes at the nominal motif frequency, if a motif spatially occurs in the domain. The frequency multiplicity is given by the motif placement count. Such relationships enable predictive reuse of local modal subspaces as a fast computational tool for new QC domains or larger-sized domains selected from the same underlying QC architecture. In a sense, the spatial occurrence of different motifs in a finite QC window may serve as the mechanical fingerprint that encodes spectral and modal information.

\subsection{Example prediction}

\begin{figure}[htbp]
    \centering

    \begin{subfigure}[b]{0.3\linewidth}
        \centering
        \includegraphics[height=3cm]{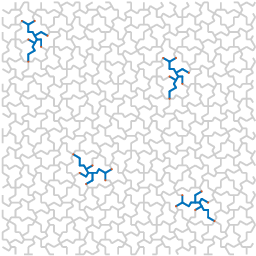}
        \caption{Placements: $335.36\,\mathrm{Hz}$.}
        \label{fig:transfer-hat-335p36-placement}
    \end{subfigure}\hfill%
    \begin{subfigure}[b]{0.3\linewidth}
        \centering
        \includegraphics[height=3cm]{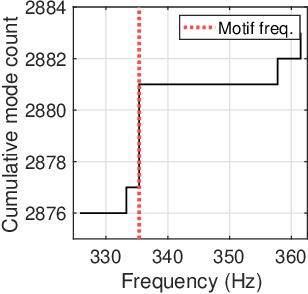}
        \caption{IDS.}
        \label{fig:transfer-hat-335p36-ids}
    \end{subfigure}\hfill%
    \begin{subfigure}[b]{0.4\linewidth}
        \centering
        \includegraphics[height=3cm]{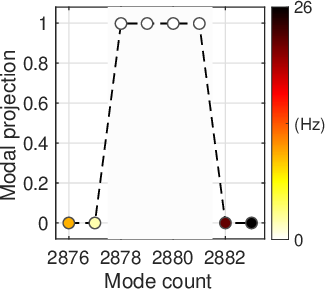}
        \caption{Modal projection.}
        \label{fig:transfer-hat-335p36-weight}
    \end{subfigure}%

    \par\vspace{2mm}

    \begin{subfigure}[b]{0.3\linewidth}
        \centering
        \includegraphics[height=3cm]{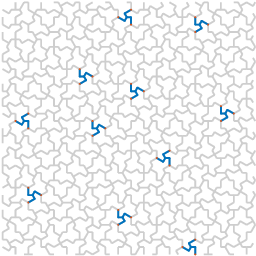}
        \caption{Placements: $472.17\,\mathrm{Hz}$.}
        \label{fig:transfer-hat-472p17-placement}
    \end{subfigure}\hfill%
    \begin{subfigure}[b]{0.3\linewidth}
        \centering
        \includegraphics[height=3cm]{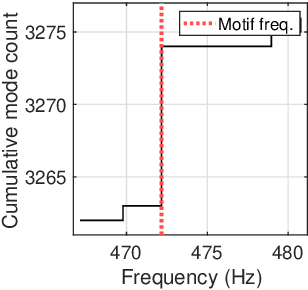}
        \caption{IDS.}
        \label{fig:transfer-hat-472p17-ids}
    \end{subfigure}\hfill%
    \begin{subfigure}[b]{0.4\linewidth}
        \centering
        \includegraphics[height=3cm]{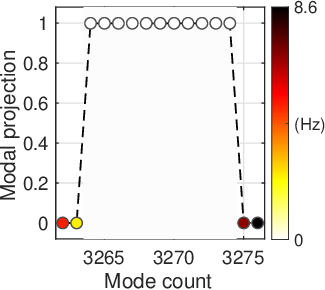}
        \caption{Modal projection.}
        \label{fig:transfer-hat-472p17-weight}
    \end{subfigure}%

    \par\vspace{2mm}

    \begin{subfigure}[b]{0.3\linewidth}
        \centering
        \includegraphics[height=3cm]{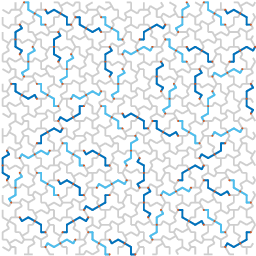}
        \caption{Placements: $498.50\,\mathrm{Hz}$.}
        \label{fig:transfer-hat-498p50-placement}
    \end{subfigure}\hfill%
    \begin{subfigure}[b]{0.3\linewidth}
        \centering
        \includegraphics[height=3cm]{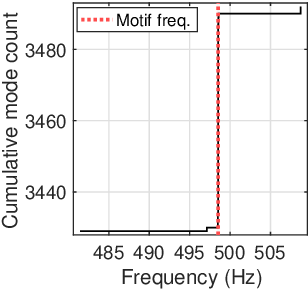}
        \caption{IDS.}
        \label{fig:transfer-hat-498p50-ids}
    \end{subfigure}\hfill%
    \begin{subfigure}[b]{0.4\linewidth}
        \centering
        \includegraphics[height=3cm]{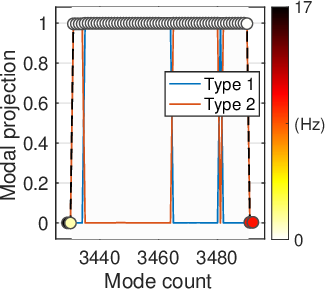}
        \caption{Modal projection.}
        \label{fig:transfer-hat-498p50-weight}
    \end{subfigure}%

    \caption{Transferred Hat lattice motifs identified in a new Hat sample with $a=30$ m domain size,
        with three screening examples from top to bottom.
        Columns show motif placements (left), IDS (middle),
        and modal projection weights with scatter color indicating absolute frequency deviation (right).}
    \label{fig:hat-transfer-a30}
\end{figure}

To demonstrate the predictive capability of the previously extracted motif library, we consider a larger Hat sample with domain size \(a=30\,\mathrm{m}\). Spatial occurrences of the previously identified motifs are identified by matching their core–ring geometry in the new domain. Example search results are shown in \cref{fig:hat-transfer-a30}. Three selected motifs (335.36 Hz, 472.17 Hz and 498.57 Hz shown in each row) are used for screening the new sample domain for prediction. The actual computed spectrum near each motif nominal frequency is shown as density of state count in the middle panel. Four and 11 spatial copies are found for the 335.36 Hz and 472.17 Hz motifs, respectively, both agreeing with the number of modes in the computed global spectrum. For the 498.50 Hz motifs, we identify (through pure geometric operations) in total 60 copies of the two motif families with 31 placements for type 1 and 29 for type 2, generating a 60-dimensional (near) degenerate subspace of the finite domain. The actual range of the frequency cluster is from 498.48 to 498.57 Hz, close to the nominal motif frequency. We further verify the modal weight of all the (near-)degenerate modes for all three cases. As shown by the right panel in \cref{fig:hat-transfer-a30}, the number of qualified modes which show near unitary modal projection for each case exactly agree with the respective motif's placement count.  




\subsection{Spatial statistics and finite-size scaling of resonant motifs}
Since the mechanical properties of QC structures are highly location-dependent and heterogeneous, a natural research goal is to understand the finite-size scaling effect of resonant motifs and the intrinsic bulk behaviors of the underlying, infinitely expansive system, in a statistically averaged sense.

We examine how locally resonant motifs populate finite domains of increasing size by screening different sample windows in a relatively large~($L=100$ m) domain of the Einstein Hat system. Square sample windows are cropped in this domain with increasing length~$a$ from 20 m to 100 m. For each examined motif family in the Einstein Hat system, we quantify its spatial occurrence and the fraction of total beam length covered by the union of its placements in the sample window. The variability due to different window locations is accounted for by moving the sample window across the domain and taking average results from the sampled windows. 

\begin{figure}[htbp]
    \centering
    \newcommand{\panelheight}{4.5cm}

    \begin{subfigure}[b]{0.48\linewidth}
        \centering
        \includegraphics[height=\panelheight]
            {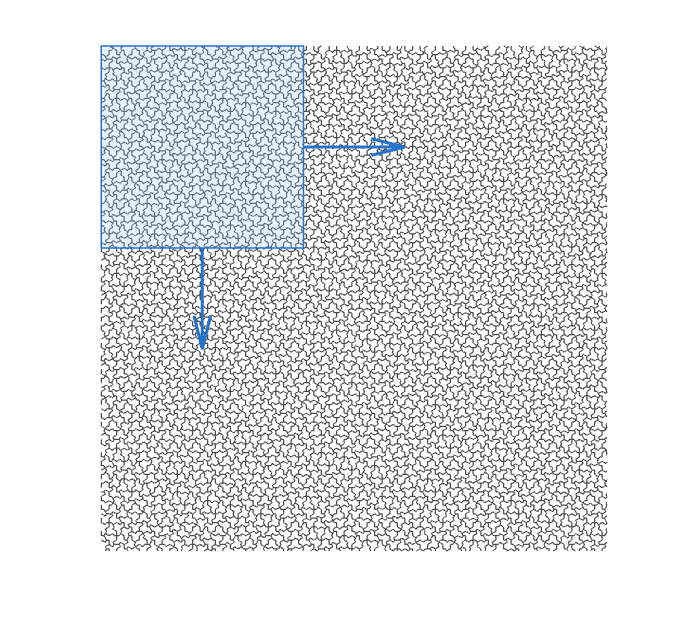}
        \caption{}
        \label{fig:full-domain-window}
    \end{subfigure}\hfill
    \begin{subfigure}[b]{0.48\linewidth}
        \centering
        \includegraphics[height=\panelheight]
            {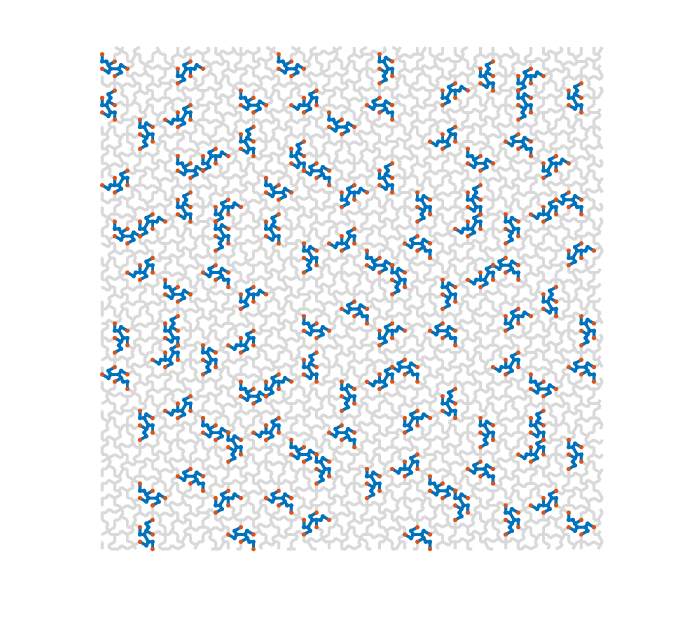}
        \caption{}
        \label{fig:motif-placement-window}
    \end{subfigure}

    \par\medskip

    \begin{subfigure}[b]{0.48\linewidth}
        \centering
        \includegraphics[height=\panelheight]
            {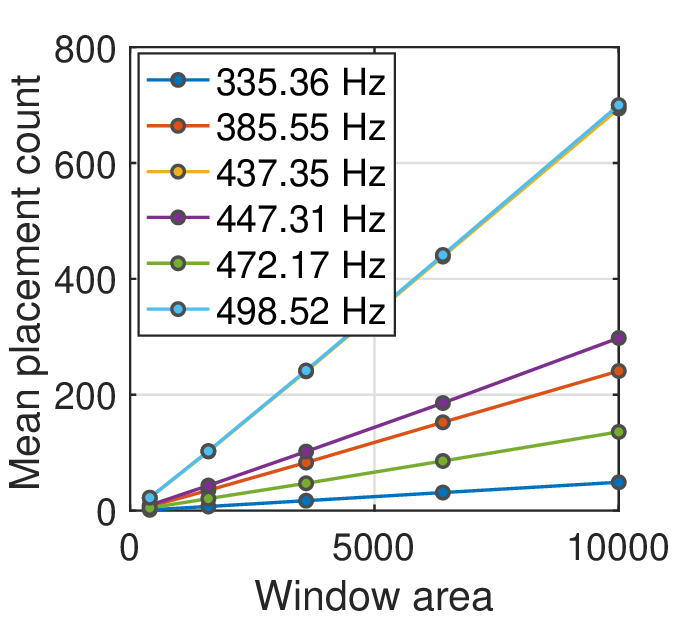}
        \caption{}
        \label{fig:count-placement}
    \end{subfigure}\hfill
    \begin{subfigure}[b]{0.48\linewidth}
        \centering
        \includegraphics[height=\panelheight]
            {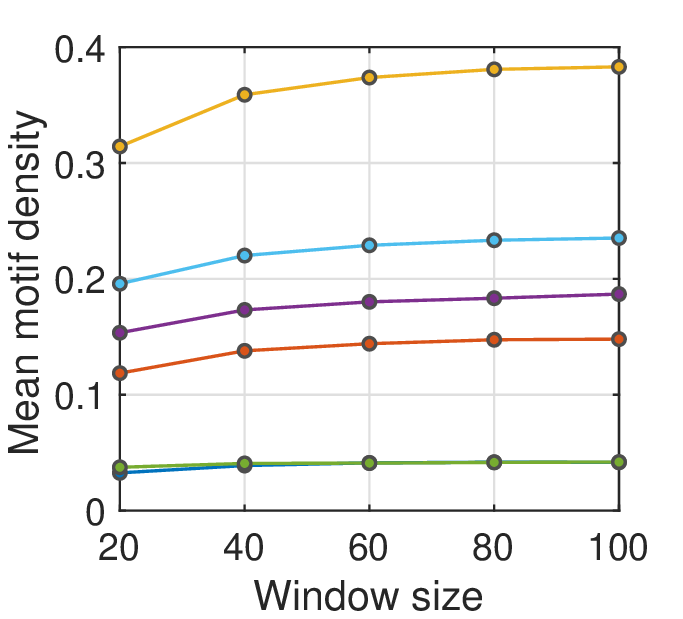}
        \caption{}
        \label{fig:count-density}
    \end{subfigure}

    \caption{Motif statistics for Einstein Hat with moving and increasing window sizes. (a) The used square domain with~$L=100$ m (grey) and an example screening window with~$a=40$ m. (b) Example motif placement for the 447.31 Hz motif in a~$a=60$ m window. (c) Averaged placement counts for the six studied motifs scale linearly with the cropped window area. (d) The mean motif mass density (beam length fraction) converges with increasing window size.}
    \label{fig:motif-window-statistics}
\end{figure}

The statistical summary of the motif search over an increasing domain size is shown in \cref{fig:motif-window-statistics}. The largest domain with~$L=100$ m is shown in \cref{fig:full-domain-window} with a small highlighted zone as the moving scanning window.
It is found that the averaged spatial occurrence for all analyzed motifs scale linearly with the screening window area~$a^2$, with different growing rates across motif families, see \cref{fig:count-placement}. Another useful measure is to consider the motif density, defined as the mass ratio of all motif copes to the total mass. Since the microstructures are constructed with the same base material and identical beam thickness, the density measure is equivalent to the beam length fraction. \cref{fig:count-density} reveals that all studied motifs have relative density converging toward stabilized values as the window size~$a$ increases.
Notably, the 437.35 Hz and 498.52 Hz families have almost equal placement counts, but cover approximately 38\% and 24\% of the beam length, respectively. Comparable numbers of motif occurrences can therefore occupy substantially different fractions of the lattice network.
The observed dependence of these measures on domain size is helpful for understanding the finite-size behavior of the resonant architecture and provides a basis for future effective descriptions of its dynamics.

\section{Dynamic applications of transferred motifs} \label{sec:transfer}
The localized motifs have desirable mathematical properties, provided by the CLS criteria \cref{eq:core_equilibrium} and \cref{eq:ring_cancellation}. The localized core motion is in theory, completely decoupled from the outer host medium, which only contacts the motif substructure through the ring nodes. This decoupled behavior inspires design of custom microstructures that exhibit desired localization behaviors. 
While CLSs are found through resonant motifs in the studied QC systems, the compact localization behaviors at these motifs do not necessarily depend on the underlying QC architecture. As the motif-boundary cancellation exactly decouples the dynamic response of the motif with its host background at the resonance frequency, the resonance motifs can therefore be placed, virtually into arbitrary host medium without losing their localization behaviors. The dynamic decoupling of resonant motifs with their host environment therefore offers beneficial design flexibility in developing architectured media, especially towards decoupled eigenmode engineering in space-constrained resonant structures \cite{thida_metamaterial_2026}. 

\subsection{Flat band generation}
\begin{figure}[htbp]
    \centering
    \begin{subfigure}[t]{0.5\textwidth}
        \centering
        \includegraphics[width=0.6\linewidth]{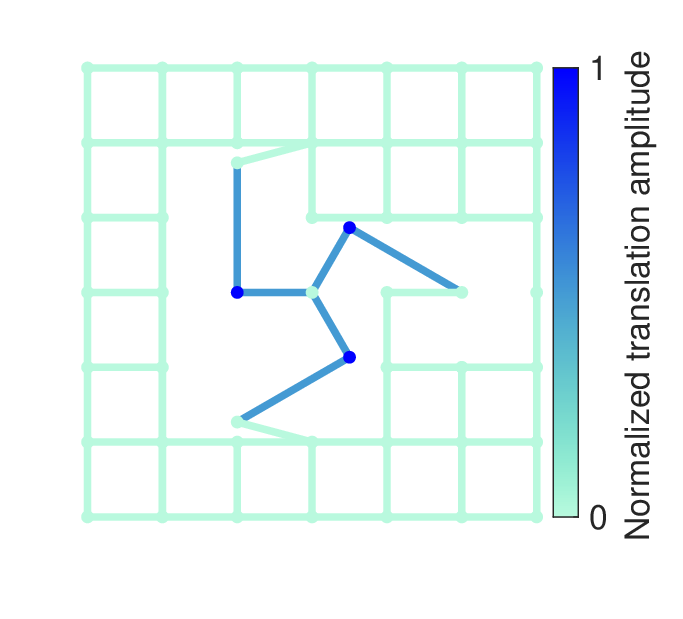}
        \caption{}
        \label{fig:flatband_mode}
    \end{subfigure}
    \begin{subfigure}[t]{0.5\textwidth}
        \centering
        \includegraphics[width=0.8\linewidth]{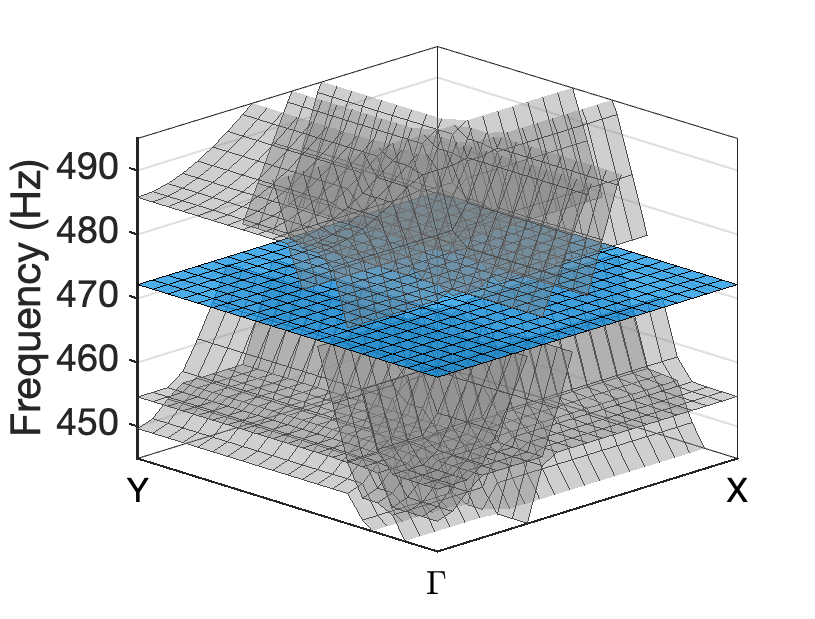}
       \caption{}
        \label{fig:flatband_band}
    \end{subfigure}
    \hfill
    \caption{(a) Example construction of a periodic unit cell with a single motif as inclusion, which also serves as the mode shape visualization at 472.17 Hz. Bloch periodic boundary condition is assigned to all boundary lines for the band structure computation. (b) The computed eigenfrequency band structure demonstrating a wavevector-independent flat band generated by the included motif.}
    \label{fig:flat_band}
\end{figure}

Flat-band systems have attracted considerable interest in photonics and phononics for spatial wave confinement \cite{samak_direct_2024}, robust transport \cite{song2023,riva_creating_2025}, controllable capture and release of waves \cite{karki_stopping_2021}, frequency-selective filtering \cite{yin_twist-tunable_2026}, and sensing \cite{riva_enhanced_2025}.
To illustrate the transfer of extracted motifs and its application in Bloch flat band generation, the 472.17 Hz Hat motif is selected as placed into a square periodic unit cell, see \cref{fig:flatband_mode}. The host periodic unit cell has side length of 3 m and internal grid spacing of 0.5 m. The host grid connects the motif through their ring nodes. Therefore the motif ring nodes now have different local properties in their corresponding stiffness and mass matrix components, as the mechanical boundary conditions change. However, the motif substructure containing all core nodes remain intact, and the ring-to-core coupling stiffness remains unchanged as well. 
This guarantees an exact flat band for the modified unit cell at 472.17 Hz, as evidenced by the computed band structure in \cref{fig:flatband_band}. The highlighted blue surface indicate a wavenumber-independent flat band, with its mode shape shown by the color map in \cref{fig:flatband_mode}. 
The host structure and its connectivity used here are chosen arbitrarily to illustrate that the motif-induced flat band can be realized independent of the host architecture.
The motif-boundary cancellation guarantees such independent resonance, and the imposed Bloch periodic boundary condition only influences the host grid. In turn, the motif-embedding approach creates the flat band, and effectively vanished group velocity at the prescribed frequency. 
Of particular significance is the independent tunability of the motif-induced flat band. By varying the material properties of the motif alone, one can effectively tune the flat band frequency and further enable non-trivial band configurations such as singular and non-singular flat bands \cite{riva_creating_2025}.
We note that conceptually similar approaches based on embedding CLS-supporting clusters have been developed in discrete tight-binding networks, where prescribed local matrix symmetries are used to generate CLSs \cite{rontgen_compact_2018}, and in electronic flat-band materials \cite{Liu_designing_2025}. The mechanical version used in this work provides a route to realizing the motif-based flat-band principle in flexible design of elastic architectured systems and broader applications in elastic wave control.

\subsection{Prescribed localization and multiplicity}

\begin{figure}[htbp]
    \centering
    \begin{subfigure}[t]{0.32\textwidth}
        \centering
        \includegraphics[width=\linewidth]{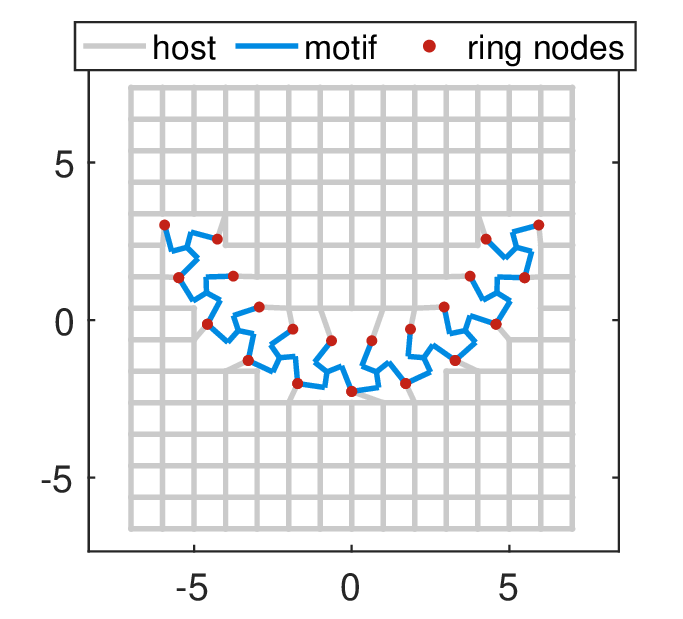}
        \caption{}
        \label{fig:motif10design}
    \end{subfigure}
    \hfill
    \begin{subfigure}[t]{0.32\textwidth}
        \centering
        \includegraphics[width=\linewidth]{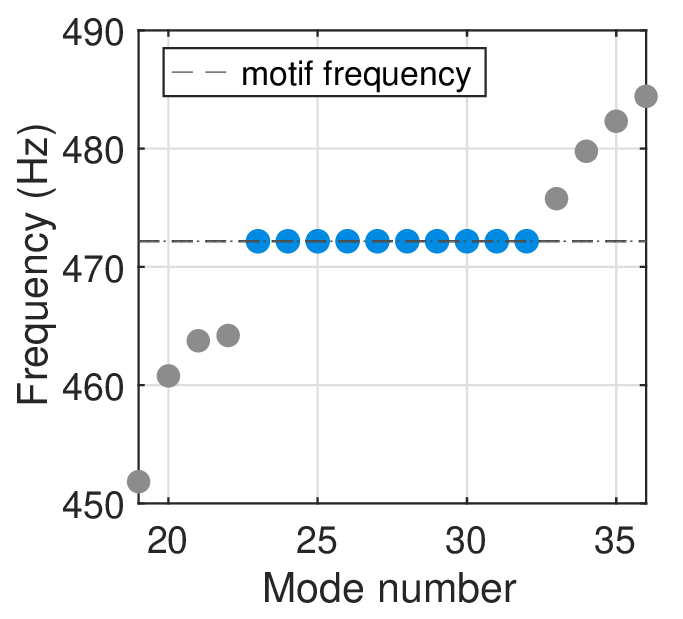}
       \caption{}
        \label{fig:motif10freq}
    \end{subfigure}
    \hfill
    \begin{subfigure}[t]{0.32\textwidth}
        \centering
        \includegraphics[width=\linewidth]{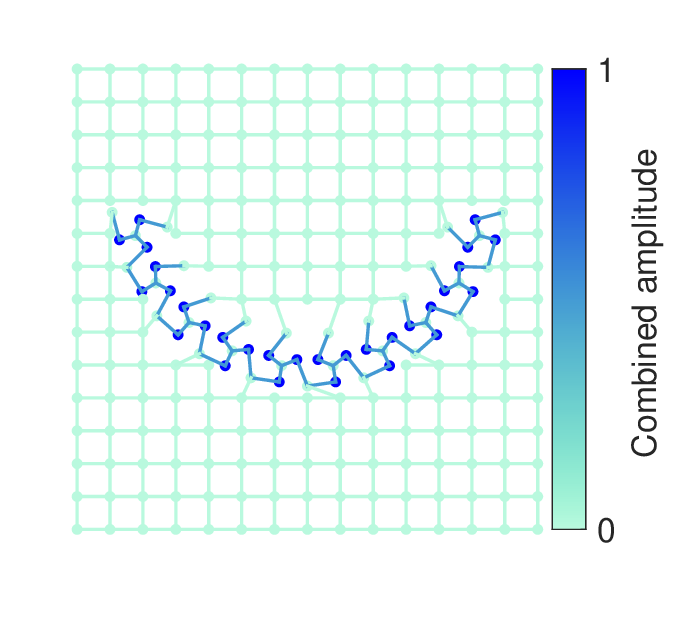}
        \caption{}
        \label{fig:motif10modes}
    \end{subfigure}
    \caption{Example design with multi-motif embedding with geometry shown in (a). The frequency distribution (b) shows that the 10 embedded motifs create a 10-fold degeneracy at the prescribed frequency of~$472.17$ Hz. The combined eigenvectors at the degeneracy exhibit localized motion at the motifs (c).}
    \label{fig:motif10}
\end{figure}

Extending the approach used in the previous example, multiple motifs of the same or different type can be together embedded in a host structure. The multi-motif placement will generate prescribed localization behavior and multiplicity at desired location and frequency, applicable to both periodic systems or non-periodic systems. In design of periodic systems, the architected periodic unit effectively becomes a supercell which can produce multiple flat bands or overlapping flat bands. For finite-size non-periodic structures, the intrinsic behavior is not characterized by Bloch band structures, and the modal basis from free vibration remains the effective descriptor for their dynamic properties. Here a non-periodic example is presented. The 472.17 Hz motif from Hat QC is again adopted, and placed with 10 connected duplicates into a square-grid host structure. The finite array architecture is shown in \cref{fig:motif10design}. The beam elements differ in their length based on nodal positions but share identical thickness, width, and material properties. Inspecting the free vibration eigenvalue spectrum, a clear 10-fold degeneracy is found at the exact motif resonance frequency 472.17 Hz, see \cref{fig:motif10freq}, with the multiplicity exactly agreeing with the motif placement count. Such a degeneracy correspond to a 10-dimensional modal subspace where all eigenvectors exhibit localized responses at this target frequency. The combined eigenvector representation in \cref{fig:motif10modes} visualizes the normalized eigenvector amplitude summation from the 10 modes, highlighting the apparent energy localization and near-stationary motion in the host grid. The multi-motif-embedded design can be used both as a finite structure, or as a supercell if periodicity is further enforced which will give rise to multi-degenerate flat bands. 
Conventional approaches to wave/vibration localization typically require engineering topological edge states in adjoining bulk domains, limiting the architectural flexibility and functional integration. However, the proposed motif-based approach, in theory, relaxes these bulk design constraints by enabling local control over both the frequency and spatial distribution of vibrational energy. This capability opens a pathway toward programmable systems that require energy confinement at prescribed locations and frequencies, with potential applications in sensing, waveguiding, and energy harvesting.


\section{Summary}

This work examines the eigen-spectrum and localization behavior of two quasicrystalline lattices constructed through mechanical beam networks. The studied architectures, especially the Einstein Hat lattice, exhibit highly localized eigenmodes with spatially confined motion, hosting a large number of compact localized states across different frequencies. The compact localization behavior is generated by destructive interference within a spatial cluster of microstructures, referred to as motifs, giving rise to independent internal dynamic motion within motifs and cancellation of motion coupling between the motifs and environment.

To analyze different localized modes, a motif extraction method is developed and applied to identify resonant motif structures that satisfy both internal dynamic equilibrium and interfacial cancellation within the applied numerical tolerances. A motif-based computational approach is further proposed for fast prediction of spectral and localization behaviors of large/unseen realizations of quasicrystalline networks. The prediction approach leverages the host-independent nature of resonant motifs. As the extracted motifs connect recurrent local geometry with strongly localized vibration patterns at known frequencies. By identifying the motifs' spatial occurrences in larger/unseen samples, the multiplicities, approximate frequencies, and locations of compact localized states can be directly predicted without the need of matrix computation.

The identified resonant motifs also benefit the design of architectured materials such as metamaterials and phononic crystals with broadened design space and functional capability. At the localized state, the motif motion is decoupled from the exterior, enabling flexible placement of such highly localized microstructures into arbitrary host domain. Such transferrable and customization localization further facilitate exciting application opportunities in sensing, energy harvesting, wave guide, and non-trival topological wave behaviors.
Two example applications are demonstrated, where the extracted motifs are transferred to new host microstructures, generating prescribed Bloch flat band and custom shaped localization zone with 10-fold degeneracy, respectively. We argue that an expansive collection of resonant motifs will be valuable in providing a diverse set of structurally distinct motifs, transferrable for different applications based on specific design requirements.


While the motif-based prediction is in theory feasible and straightforward, we note that two practical challenges could potentially affect the prediction accuracy. First, a full implementation of the motif-based prediction and statistical description of QC dynamics requires an inclusive and complete collection of all possible motifs that generate CLS within the interested frequency range. A new window of finite QC domain may contain previously unsampled local environments or coupled configurations of localized regions, potentially introducing additional resonant states beyond those represented by the original library. Establishing motif completeness across different domain locations/sizes requires a separate analysis. Second, selecting a finite QC sample truncates the network at its boundary, which alters the local connectivity near boundaries. This can shift motif resonance frequencies near the boundary or introduce additional one-off states that are boundary-localized and not represented by a validated motif. 

We suggest future work on this topic focus on: (1) Systematic construction of a comprehensive motif library and assessment of its completeness within prescribed frequency ranges and associated with the size of analysis domain; (2) Classification of motif geometries and associated vibration modes, including mixed modes, local degeneracies, and effects of boundary truncation and (3) Experimental validation of the predicted localization and development of designs tailored to specific applications.

\section*{Acknowledgments}
The authors wish to thank Dr. Shiwen Zhang from Department of Mathematics and Statistics,
University of Massachusetts Lowell, for invaluable suggestions and discussions.

\bibliographystyle{unsrtnat}
\bibliography{refs}

\end{document}